\pdfoutput=1
\documentclass{article}

\usepackage{PRIMEarxiv}

\usepackage[T1]{fontenc}
\usepackage{amssymb}
\usepackage{amsmath}
\usepackage{booktabs}
\usepackage{tabularx}
\usepackage{microtype}
\usepackage{graphicx}
\usepackage{xcolor}
\usepackage[round]{natbib}
\usepackage{xurl}
\usepackage{hyperref}
\hypersetup{colorlinks=true, linkcolor=blue, citecolor=blue, urlcolor=blue}
\hypersetup{pdftitle={Would You Notice? How Users Respond When a Large Language Model Assistant Is Silently Updated},
  pdfauthor={Zihan Chen, Di Zhu, Lei Nico Zheng},
  pdfkeywords={generative AI, large language models, chatbots, silent model updates, instance-based learning, reliance on AI, user engagement, conversation logs}}
\graphicspath{{figures/}}

\newcommand{\AoneReaskD}{+1.7}
\newcommand{\AoneReaskP}{0.02}
\newcommand{\AoneSecondD}{+2.0}
\newcommand{\AoneSecondP}{0.41}
\newcommand{\AskRestExpD}{+1.7}
\newcommand{\AskRestExpPost}{5.7}
\newcommand{\AskRestExpPre}{3.9}
\newcommand{\AskRestExpSE}{2.0}
\newcommand{\AtwoAuc}{0.99}
\newcommand{\AtwoExitD}{$-$0.2}
\newcommand{\AtwoExitP}{0.82}
\newcommand{\AtwoRetD}{+3.3}
\newcommand{\AtwoRetP}{0.05}
\newcommand{\AtwoSecondD}{$-$0.2}
\newcommand{\AtwoSecondP}{1.00}
\newcommand{\AucPlMed}{0.57}
\newcommand{\AucPlN}{28}
\newcommand{\AucPromptMax}{0.62}
\newcommand{\AucPromptMin}{0.55}
\newcommand{\AucPromptPlMax}{0.65}
\newcommand{\AucPromptPlMin}{0.52}
\newcommand{\AucSilentMax}{0.88}
\newcommand{\AucSilentMin}{0.70}
\newcommand{\AucStratMax}{0.94}
\newcommand{\AucStratMin}{0.73}
\newcommand{\AucStratPlMax}{0.68}
\newcommand{\ChgCutoffQ}{18}
\newcommand{\ChgGenuine}{11}
\newcommand{\ChgGenuineNoChange}{6}
\newcommand{\ChgOther}{193}
\newcommand{\ChgTotal}{222}
\newcommand{\CodeReqFullPost}{42.9}
\newcommand{\CodeReqFullPre}{35.0}
\newcommand{\CodeReqNoCodePost}{53.3}
\newcommand{\CodeReqNoCodePre}{57.8}
\newcommand{\CodeReqPhPost}{3.8}
\newcommand{\CodeReqPhPre}{7.2}
\newcommand{\DefensDiff}{+0.7}
\newcommand{\DefensDiffSE}{4.1}
\newcommand{\DefensExpD}{+0.2}
\newcommand{\DefensExpPost}{4.8}
\newcommand{\DefensExpPre}{4.7}
\newcommand{\DefensExpSE}{3.9}
\newcommand{\DetEnoughSilent}{0}
\newcommand{\DetMedVisits}{1}
\newcommand{\DetNMax}{946}
\newcommand{\DetNMin}{94}
\newcommand{\DetNPhLone}{2{,}100}
\newcommand{\DetPNinetyMax}{7}
\newcommand{\DetPNinetyMin}{5}
\newcommand{\DetPNinetyNineMax}{38}
\newcommand{\DetPNinetyNineMin}{19}
\newcommand{\DetVisitorsSilent}{30{,}177}
\newcommand{\DidLtwoPostSmall}{23.1}
\newcommand{\DidLtwoPreSmall}{28.1}
\newcommand{\DidNPlacebo}{88}
\newcommand{\DidSecondPlSD}{3.9}
\newcommand{\ExpAddrAny}{50}
\newcommand{\ExpAddrBoth}{25}
\newcommand{\ExpAddrDefPost}{4}
\newcommand{\ExpAddrDefPre}{6}
\newcommand{\ExpAddrPost}{37}
\newcommand{\ExpAddrPre}{38}
\newcommand{\ExpNPost}{457}
\newcommand{\ExpNPre}{279}
\newcommand{\ExpPhCodePost}{9.8}
\newcommand{\ExpPhCodePre}{19.0}
\newcommand{\ExpVis}{173}
\newcommand{\GrpDiffHi}{+5.5}
\newcommand{\GrpDiffLo}{$-$2.7}
\newcommand{\GrpDiffSecond}{0.0}
\newcommand{\GrpDiffSecondSE}{1.1}
\newcommand{\IdqEventPost}{242}
\newcommand{\IdqEventPre}{204}
\newcommand{\IdqLthreeFirst}{24}
\newcommand{\IdqLthreeOpen}{10}
\newcommand{\IdqLthreeRate}{2.8}
\newcommand{\IdqLthreeRateBefore}{0.7}
\newcommand{\IdqRateLarge}{0.62}
\newcommand{\IdqRateSmall}{0.15}
\newcommand{\ImpliedSecond}{+0.4}
\newcommand{\LatePlN}{42}
\newcommand{\LfiveDidSecond}{$-$4.4}
\newcommand{\LfiveHeadPost}{15}
\newcommand{\LfiveHeadPre}{32}
\newcommand{\LfiveLateExit}{$-$2.3}
\newcommand{\LfiveLateExitDid}{$-$2.5}
\newcommand{\LfiveLateExitExper}{$-$6.5}
\newcommand{\LfiveLenPost}{1{,}237}
\newcommand{\LfiveLenPre}{1{,}858}
\newcommand{\LfiveNewPre}{51}
\newcommand{\LfiveRetD}{+3.4}
\newcommand{\LfiveRetP}{0.01}
\newcommand{\LfiveRetPre}{22.1}
\newcommand{\LfiveSecondD}{$-$0.6}
\newcommand{\LfiveSecondPre}{55.0}
\newcommand{\LfiveShareNew}{100}
\newcommand{\LfourSecondD}{+0.8}
\newcommand{\LfourSecondP}{0.75}
\newcommand{\LfourShareNew}{52}
\newcommand{\LoneBack}{18.1}
\newcommand{\LoneBackBase}{2{,}379}
\newcommand{\LoneBackN}{430}
\newcommand{\LoneBackPl}{17.8}
\newcommand{\LoneBoldPost}{41}
\newcommand{\LoneBoldPre}{22}
\newcommand{\LoneDidSecond}{$-$0.8}
\newcommand{\LoneHeadPost}{22}
\newcommand{\LoneHeadPre}{8}
\newcommand{\LoneLateExit}{$-$1.6}
\newcommand{\LoneLateExitDid}{+1.5}
\newcommand{\LonePhPost}{6.9}
\newcommand{\LonePhPre}{14.1}
\newcommand{\LoneSecondD}{$-$0.5}
\newcommand{\LoneSecondP}{0.94}
\newcommand{\LoneSecondPre}{51.0}
\newcommand{\LooSecondMax}{+0.4}
\newcommand{\LooSecondMin}{0.0}
\newcommand{\LthreeBack}{19.0}
\newcommand{\LthreeBackPl}{18.8}
\newcommand{\LthreeDidSecond}{$-$2.1}
\newcommand{\LthreeLateExit}{$-$3.0}
\newcommand{\LthreeLateExitDid}{$-$2.3}
\newcommand{\LthreeLateExitFirst}{$-$4.5}
\newcommand{\LthreeSecondD}{+0.5}
\newcommand{\LthreeShareNew}{68}
\newcommand{\LtwoBack}{17.8}
\newcommand{\LtwoBackPl}{18.5}
\newcommand{\LtwoDidSecond}{+6.0}
\newcommand{\LtwoDidSecondP}{0.08}
\newcommand{\LtwoLenPctAbs}{11}
\newcommand{\LtwoSecondD}{+0.4}
\newcommand{\NClean}{866{,}527}
\newcommand{\NCleanLarge}{298{,}390}
\newcommand{\NCleanSmall}{568{,}137}
\newcommand{\NEventsSilent}{seven}
\newcommand{\NPeriod}{1{,}072{,}983}
\newcommand{\NPlacebo}{641}
\newcommand{\NRelease}{3{,}199{,}860}
\newcommand{\NVisitors}{217{,}588}
\newcommand{\NextExit}{35.7}
\newcommand{\NextExtend}{35.4}
\newcommand{\NextNewtask}{11.2}
\newcommand{\NextReask}{13.9}
\newcommand{\NextRepair}{1.4}
\newcommand{\NextRetry}{2.4}
\newcommand{\PhFixNo}{1.3}
\newcommand{\PhFixYes}{4.8}
\newcommand{\PoolAllIdq}{+0.18}
\newcommand{\PoolAllIdqHi}{+0.14}
\newcommand{\PoolAllIdqLo}{$-$0.33}
\newcommand{\PoolAllSecond}{$-$1.5}
\newcommand{\PoolAllSecondHi}{+2.8}
\newcommand{\PoolAllSecondLo}{$-$2.9}
\newcommand{\PoolAnnSecond}{+0.9}
\newcommand{\PoolAnnSecondHi}{+2.7}
\newcommand{\PoolAnnSecondLo}{$-$3.2}
\newcommand{\PoolBothSecond}{+0.1}
\newcommand{\PoolBothSecondSE}{0.9}
\newcommand{\PoolExitSixty}{+0.1}
\newcommand{\PoolExitSixtySE}{0.5}
\newcommand{\PoolExitTen}{+0.4}
\newcommand{\PoolExitTenSE}{0.5}
\newcommand{\PoolLargeExit}{+0.1}
\newcommand{\PoolLargeReask}{$-$0.2}
\newcommand{\PoolLargeRet}{$-$0.3}
\newcommand{\PoolLargeSecond}{+0.2}
\newcommand{\PoolLargeSecondBase}{53.3}
\newcommand{\PoolLargeSecondSE}{0.5}
\newcommand{\PoolOneSecond}{+0.2}
\newcommand{\PoolOneSecondSE}{0.8}
\newcommand{\PoolRetOne}{$-$0.1}
\newcommand{\PoolRetOneSE}{0.3}
\newcommand{\RobMaxAbs}{1.8}
\newcommand{\RuleAnsFive}{6}
\newcommand{\RuleAnsFiveFaMax}{5.4}
\newcommand{\RuleAnsFiveFaMin}{5.1}
\newcommand{\RuleAnsFiveSilent}{5}
\newcommand{\RuleBehFive}{1}
\newcommand{\RuleBehFiveFaMax}{8.6}
\newcommand{\RuleBehFiveFaMin}{6.5}
\newcommand{\RuleBehFiveSilent}{0}
\newcommand{\RxNYes}{2{,}505}
\newcommand{\RxPostPlSdMax}{12}
\newcommand{\RxPostPlSdMin}{7}
\newcommand{\RxRegRepeatAbs}{9.7}
\newcommand{\RxRegRepeatSE}{3.5}
\newcommand{\RxRegSecond}{$-$10.7}
\newcommand{\RxRegSecondAbs}{10.7}
\newcommand{\RxRegSecondSE}{2.4}
\newcommand{\RxRepeatNo}{11.7}
\newcommand{\RxRepeatYes}{22.2}
\newcommand{\RxRetNo}{49.7}
\newcommand{\RxRetYes}{41.9}
\newcommand{\RxSecondNo}{49.1}
\newcommand{\RxSecondYes}{38.5}
\newcommand{\RxShare}{2.6}
\newcommand{\SecondSDLargeMax}{2.6}
\newcommand{\SecondSDLargeMin}{2.2}
\newcommand{\SecondSELargeMax}{1.6}
\newcommand{\SgIpExpRet}{$-$0.2}
\newcommand{\SgIpExpRetP}{0.86}
\newcommand{\SgIpExpSecond}{$-$0.1}
\newcommand{\SgIpExpSecondP}{0.33}
\newcommand{\SgIpExpSecondSE}{0.8}
\newcommand{\SgIpFirstRet}{+1.1}
\newcommand{\SgIpFirstRetP}{0.14}
\newcommand{\SgIpFirstSecond}{$-$0.1}
\newcommand{\SgIpFirstSecondP}{0.77}
\newcommand{\SgIpFirstSecondSE}{0.7}
\newcommand{\SgUidExpSecond}{$-$2.1}
\newcommand{\SgUidExpSecondP}{0.25}
\newcommand{\SgUidExpSecondPlMean}{$-$5.1}
\newcommand{\ShareCode}{13}
\newcommand{\ShareEnglish}{56}
\newcommand{\ShareHeavy}{15.5}
\newcommand{\ShareKept}{80.8}
\newcommand{\ShareMobile}{20}
\newcommand{\ShareOneConv}{56}
\newcommand{\ShareScripted}{3.7}
\newcommand{\SoneBack}{13.9}
\newcommand{\SoneBackPl}{14.3}
\newcommand{\SoneDiscPost}{0.8}
\newcommand{\SoneDiscPre}{5.0}
\newcommand{\SoneLenPctAbs}{40}
\newcommand{\SoneLenPost}{730}
\newcommand{\SoneLenPre}{520}
\newcommand{\SoneRefDrop}{4.1}
\newcommand{\SoneRefPost}{2.9}
\newcommand{\SoneRefPre}{7.0}
\newcommand{\SoneRetD}{+1.5}
\newcommand{\SoneRetP}{0.15}
\newcommand{\SoneSecondD}{$-$3.7}
\newcommand{\SoneSecondP}{0.25}
\newcommand{\SpExitHi}{+1.3}
\newcommand{\SpExitLo}{$-$2.3}
\newcommand{\SpLastPairB}{13 June 2024}
\newcommand{\SpNDisjoint}{245}
\newcommand{\SpPairA}{151}
\newcommand{\SpPairB}{111}
\newcommand{\SpReaskHi}{+0.3}
\newcommand{\SpReaskLo}{$-$0.7}
\newcommand{\SpRetHi}{+1.6}
\newcommand{\SpRetLo}{$-$2.5}
\newcommand{\SpSecondHi}{+2.9}
\newcommand{\SpSecondHiDj}{+2.9}
\newcommand{\SpSecondLo}{$-$1.0}
\newcommand{\SpSecondLoDj}{$-$1.1}
\newcommand{\SpSecondPlSD}{1.0}
\newcommand{\SpSingle}{193}
\newcommand{\StwoReaskD}{+5.1}
\newcommand{\StwoReaskP}{0.05}
\newcommand{\StwoSecondD}{$-$9.0}
\newcommand{\StwoSecondP}{0.05}
\newcommand{\WithinSecond}{+0.2}
\newcommand{\WithinSecondSE}{0.7}
\newcommand{\WithinVis}{1{,}288}

\title{Would You Notice?\\How Users Respond When a Large Language\\Model Assistant Is Silently Updated}

\author{
  Zihan Chen \\
  Stevens Institute of Technology \\
  Hoboken, NJ, USA \\
  \texttt{zchen61@stevens.edu} \\
  \And
  Di Zhu \\
  Stevens Institute of Technology \\
  Hoboken, NJ, USA \\
  \texttt{dzhu1@stevens.edu} \\
  \And
  Lei Nico Zheng \\
  University of Massachusetts Boston \\
  Boston, MA, USA \\
  \texttt{lei.zheng@umb.edu} \\
}

\begin{document}
\maketitle

\begin{abstract}
Providers of AI assistants routinely replace the model behind an assistant's name without telling its users. Research on AI use, grounded in instance-based learning, holds that people learn a system from experience and adapt their use. We observe what users of a free chatbot service built on large language models did at seven unannounced replacements and two announced ones, dated by the service's public code history and observed in its public conversation logs (\NClean{} conversations, April 2023 to September 2024). The answers changed every time: a text classifier separates replies written before and after a replacement with an AUC of \AucSilentMin{} to \AucSilentMax{}, against \AucPlMed{} at dates without one, while users' requests alone do not separate the two weeks. At single replacements, ``As an AI language model'' openings fell from \SoneDiscPre\% to \SoneDiscPost\% of first replies, and coding requests answered with code free of placeholders rose from \CodeReqFullPre\% to \CodeReqFullPost\%. Use did not follow. Across the five replacements of the GPT-4 model the share of conversations with a follow-up changed by \PoolLargeSecond{} points, with the effect placed between \SpSecondLo{} and \SpSecondHi{} points, and experienced and first-time visitors responded alike. Visitors who had met the old model's gaps in code kept asking for complete code, and a search for remarks that the assistant had changed finds \ChgGenuine. Use did follow single answers: conversations that begin with a declining reply are \RxRegSecondAbs{} points less likely to continue. Use registered the answer at hand, not the model behind it: no visitor had enough conversations to tell the versions apart, and experience with the old model carried over in no way the logs can show. Measures of the answers flag \RuleAnsFiveSilent{} of the 7 silent replacements at a 5\% false-alarm budget; measures of engagement flag none.
\end{abstract}

\keywords{generative AI \and large language models \and chatbots \and silent model updates \and instance-based learning \and reliance on AI \and user engagement \and conversation logs}

\section{Introduction}

On 25 January 2024, OpenAI released a new version of its GPT-4 Turbo model and wrote that it ``is intended to reduce cases of `laziness' where the model doesn't complete a task'' \citep{openai2024embedding}. Seven weeks later, the operators of a free chatbot service changed one line of the service's code so that the new version answered in place of the old one. The page that visitors saw stayed the same, with the same title and the same text box. In the week before the change, \LoneBackBase{} visitors used the service's GPT-4 pages, and \LoneBackN{} of them came back in the week after. None of them was told that a different model was now answering.

Replacements like this are a routine part of how AI assistants are run. A product name such as ``ChatGPT'' or ``Claude'' stays fixed while the model behind it is revised, re-pointed or swapped, often without notice \citep{chen2024chatgpt, ma2024prompt}. Users argue at length about whether an assistant ``has changed'', and providers sometimes confirm a change and sometimes deny one. Whether users can tell matters for several parties. A provider that monitors engagement to catch a bad update is assuming that users react to one. A regulator who weighs a duty to disclose model changes needs to know whether users would otherwise find out. A user who relies on an assistant for work is assuming that an assistant that behaves differently would be noticed.

Research on how people use AI systems suggests that they would. Its premise is that people learn how good a system is from what it does for them and adjust their use. Investors adjust how much they rely on a robo-advisor after its recent performance \citep{ge2021robo}, and managers' willingness to delegate to an AI follows their running appraisal of its decisions \citep{liu2025delegation}. Instance-based learning theory explains how: people store each experience as a situation, an action and its outcome, and draw on it when a similar situation recurs \citep{gonzalez2003instance}. When a generative model improves, users change how they ask: in a task with a clear target, half of a better image generator's advantage came from users rewriting their prompts over repeated attempts \citep{jahani2026prompt}. On this view, a replacement that removes a familiar shortcoming should carry into later use, most among the users who knew the old model.

The same theory says when it will not. Experience carries over when the next decision resembles earlier ones and when feedback shows the result of the user's action. A visitor to a general-purpose chat assistant sees a handful of answers a week, each to a different request, and a replacement changes how often each kind of answer occurs by a few points. If users react to the answer in front of them and little carries over, a replacement moves use only by the change in the mix of answers times the reaction to an answer, a fraction of a point. The two accounts part on observable things: whether the response exceeds that product, whether it is larger for experienced users, whether it builds over weeks, and whether users who worked around the old model's shortcomings stop doing so. Existing evidence cannot tell them apart. Users post about changes that were announced or widely reported \citep{defreitas2026mourning, lai2026keep4o} and describe silent updates as a loss of control in interviews \citep{ma2024schrodinger}. In an online experiment, people judging whether the model behind a tool had been swapped were correct in 48.87\% of comparisons \citep{mohanty2025lies}. Logs show that what users write drifts in the months after a service changes its model \citep{qiu2025lockin}. None of these studies observes the continued use of a deployed assistant around replacements its users were not told about.

This paper asks that question. We study a free chatbot service that gave visitors access to OpenAI models through a simple web page and recorded the conversations, with consent, in what became the public WildChat data \citep{zhao2024wildchat}. Two features of this setting make the question answerable. First, the service's source code is public, and its revision history records the minute at which the operators changed the model. It also records whether anything a visitor could see changed at the same time. Second, each logged reply carries the exact model version that wrote it, so we can verify every replacement in the logs. Between April 2023 and September 2024 the record contains \NEventsSilent{} replacements in which nothing on the chat page changed, which we call silent, and two in which the page's title changed too. Five of the silent replacements were made by the operators and are dated by the code history; two were made by the provider, which updated the model behind the name the service used, and are dated by the logs. We compare the week before each replacement with the week after it, and we judge the difference against the differences between adjacent weeks in which nothing was replaced.

We report four findings.

\emph{The answers changed.} A text classifier trained to separate first replies from the week before a silent replacement and the week after it reaches an AUC between \AucSilentMin{} and \AucSilentMax. In weeks with no replacement the same exercise gives \AucPlMed, and the users' requests alone do not separate the two weeks. The changes are of a kind a reader of the replies could see. At the first GPT-3.5 replacement, the share of first replies that open with ``As an AI language model'' fell from \SoneDiscPre\% to \SoneDiscPost\% and the median reply became \SoneLenPctAbs\% longer. At the January 2024 ``laziness'' update, the share of coding requests answered with code in which no placeholder is left rose from \CodeReqFullPre\% to \CodeReqFullPost\%, and the share of replies formatted with headings rose from \LoneHeadPre\% to \LoneHeadPost\%. At another replacement, the median reply became a third shorter.

\emph{Users said almost nothing.} A search of the \NClean{} conversations for remarks that the assistant had changed, read in full, finds \ChgGenuine, and most of those were made when nothing had. Questions about which model is answering are more common. Their one clear burst follows the replacement that fell on the day of a widely publicized product launch, and many of those questions came before the assistant had written a word.

\emph{Engagement did not follow.} Pooled over the five GPT-4 replacements, the share of conversations in which the user writes a second message changed by \PoolLargeSecond{} percentage points. Judged against the variation between ordinary weeks, the data place the effect between \SpSecondLo{} and \SpSecondHi{} points. The shares of users who do nothing further, who send the same request again in a new session, and who come back within a week are equally flat. The same holds for visitors first seen at least a week before the change, for first-time visitors, and for the same visitors observed on both sides. Visitors who had met the old model's incomplete code went on asking for complete code after the update that halved the gaps they met. Two single-event movements remain open: a fall in follow-ups at one GPT-3.5 replacement that began before it, and a rise in return visits after one GPT-4 replacement.

\emph{Users do react, to answers.} Our measures are sensitive to what an assistant does. Conversations whose first reply declines the request are \RxRegSecondAbs{} points less likely to continue and \RxRegRepeatAbs{} points more likely to end in a repeated request. A decline is one answer, and a replacement changes the mix of answers by a few points, so the implied change in aggregate behavior is a fraction of a point.

Taken together, the findings locate where a change in an AI assistant registers. The replacements changed the answers enough for a classifier to separate them, and use followed the answers one at a time: it changed with a declining reply and did not change with the model, among new and experienced visitors alike.

The paper makes three contributions. First, it sets a field limit for the account of learning from experience. Studies of reliance and of prompt adaptation \citep{ge2021robo, liu2025delegation, jahani2026prompt} show users adjusting to an AI system when they meet comparable decisions repeatedly and see their outcomes. Around silent replacements of a general-purpose assistant, use showed none of the implications of carryover that the data can check, and no visitor had enough conversations to tell the versions apart. Instance-based learning predicts this when similar situations rarely recur. The contribution is to show that the condition binds in the field for a widely used class of systems, and to state what follows from it: a user's own workaround can hide an improvement that has already happened. The data are consistent with this proposition, and a prospective study can test it. Second, it provides field evidence on continued use around dated, unannounced model replacements, with each estimate judged against the variation of ordinary weeks, a design that separates a response to a change from the drift of a free service's traffic. Third, it shows what follows for practice: because use does not register a replacement that measurably changes the answers, an operator who watches engagement will not see silent updates. Under one alarm rule with a 5\% false-alarm budget, measures of the answers flag \RuleAnsFiveSilent{} of the 7 silent replacements and measures of engagement flag none.

\section{Background and Competing Predictions}

\subsection{Learning to use AI from experience}

Research on how people use AI systems in information systems and management science shares a premise: people learn how good a system is from what it does for them, and they adjust how they use it. Investors on a lending platform change how much they rely on a robo-advisor after its recent performance \citep{ge2021robo}. In repeated decisions, people rely more on a superior algorithm, and under heavy load they increasingly default to it \citep{snyder2026reliance}, and telling them how sure an AI is and how its past decisions turned out improves how they delegate \citep{taudien2026enhancing}. Showing managers reports of an algorithm's performance, favorable or unfavorable, improves their decisions \citep{lu2026performance}.

Instance-based learning theory gives this premise a mechanism \citep{gonzalez2003instance}. People store experiences as instances that hold the situation, the action they took and the outcome. When a situation recurs, they recognize it by its similarity to stored instances, retrieve what worked, and refine their knowledge with feedback on the result of their action. \citet{liu2025delegation} bring the theory to human--AI collaboration: in a longitudinal study of 875 store managers, continuous appraisal of the AI's performance shapes willingness to delegate, which in turn shapes the next appraisal, so that delegation drifts up for some managers and down for others. The premise extends to generative AI. In two experiments, \citet{jahani2026prompt} had 3,750 participants write prompts for two versions of an image generator, assigned without being told which, and found that in a task with a clear target about half of the better model's advantage came from users changing how they wrote their prompts over repeated attempts. Research on software updates reaches a parallel conclusion for continued use: feature updates raise users' intention to keep using a system by exceeding their expectations, while updates without new features do not \citep{fleischmann2016role}, and users revise how they use a system when they meet a discrepancy \citep{sun2012revisions}.

The theory also says when learning stalls. Instances inform a decision only when the decision resembles them, and feedback teaches only about the action that was taken. \citet{devericourt2026machine} show formally that a decision maker who can check a machine's correctness only on the tasks they act on may never learn whether the machine is better. In the studies above, users meet the same kind of decision repeatedly and see the outcome of each: returns, store results, the target image.

\subsection{Model updates and whether people notice them}

The model behind a deployed assistant changes often. Providers release dated versions of a model and keep an alias that points to the newest one, so a service built on the alias changes whenever the provider moves it. \citet{chen2024chatgpt} compared the March 2023 and June 2023 versions of GPT-3.5 and GPT-4 on seven tasks and found large differences in accuracy, in willingness to answer sensitive questions and in the formatting of code, and \citet{ma2024prompt} describe prompts that worked on one version regressing on the next. \citet{echterhoff2024muscle} measure the instances a model update turns from right to wrong, and \citet{bansal2019updates} show that an update that raises a model's accuracy can lower the performance of the person working with it, because what the person learned about the old model no longer holds. \citet{hatherley2025moving} names the resulting problem update opacity: users cannot understand how or why an update changed a system's behavior.

Evidence on whether users notice comes in three kinds. After changes that were announced or widely reported, users post about them in large numbers. \citet{defreitas2026mourning} find that negative posts rose by 24.7 and 13.0 percentage points after the removal of a feature from a companion chatbot and after the replacement of GPT-4o by GPT-5. \citet{lai2026keep4o} documents collective protest after that replacement, and \citet{rahimzadeh2026expectation} document backlash and recovery in sentiment around releases. In interviews, users describe silent updates as a loss of control \citep{ma2024schrodinger}, and workers whose income depends on an opaque algorithm work actively to make sense of it \citep{mohlmann2023sensemaking}. In controlled tasks, people judging whether the model behind a facial-recognition tool had been swapped were correct in 48.87\% of comparisons that mixed real swaps with unchanged models \citep{mohanty2025lies}. In an online experiment with a silently updated AI advisor, whether people sought its advice followed their attitudes toward AI, while how much those who sought it relied on it depended on the earlier system \citep{spillner2026poison}. None of this evidence observes users of a deployed assistant around a replacement they were not told about.

\subsection{Two accounts of what users do}

These literatures imply two accounts of what users of a chat assistant do when its model is replaced without notice. Both agree that users react to the answer in front of them. They differ on whether anything about the model carries from one conversation to the next.

\emph{Carryover.} On the first account, experience with the assistant accumulates and shapes later use. A replacement that removes a familiar shortcoming, such as incomplete code or needless disclaimers, gives users answers that differ from those their stored instances lead them to expect. Users with more experience of the old model hold more such instances and should respond more, and the response should build as new instances accumulate. Users who had learned to work around the shortcoming, for example by asking explicitly for the full code, should drop the workaround once complete code arrives without it, as users in \citet{jahani2026prompt} rewrote their prompts for a better model. The sign of the change in continued use is open: a better first answer can end a task sooner or invite a substantive follow-up.

\emph{The answer at hand.} On the second account, the conditions for carryover are rarely met. A visitor to a general-purpose assistant sees a handful of answers a week, each to a different request, so few instances resemble the next decision. A replacement shifts how often each kind of answer occurs by a few points, so even a recurring situation offers weak feedback. A user who guards against the old shortcoming sees only how the assistant performs with the guard in place, much as the decision maker in \citet{devericourt2026machine} learns about a machine only from the tasks they act on. Users still react to each answer, continuing after a useful one and repeating or leaving after a refusal, so aggregate use moves by the shift in the mix of answers times that reaction: a fraction of a point, alike for experienced and new users. A replacement can still be noticed in a single encounter when it adds a salient capability or ends a familiar routine; the changes studied here shift rates instead.

Table~\ref{tab:predictions} sets out the implications. Some are shared, and these are checks. Others differ, and for these the table states what would count against the account of the answer at hand. The outcome was open: the research above shows users adapting to AI systems, and a field result in that direction, such as experienced users dropping a workaround, would have been as sensible as the opposite.

\begin{table}[t]
\centering
\caption{Implications of the two accounts when the model behind a chat assistant is replaced without notice, and where the evidence is reported.}
\label{tab:predictions}
\footnotesize
\begin{tabularx}{\textwidth}{>{\raggedright\arraybackslash}p{3.3cm}>{\raggedright\arraybackslash}X>{\raggedright\arraybackslash}X>{\raggedright\arraybackslash}p{1.5cm}}
\toprule
Observable & Carryover & The answer at hand & Section \\
\midrule
\multicolumn{4}{l}{\emph{Shared (checks)}} \\
Answers & Change at the replacement & Change at the replacement & \ref{sec:answers} \\
Reaction to a single answer & Present & Present & \ref{sec:mechanism} \\
\midrule
\multicolumn{4}{l}{\emph{Different (what would count against the answer at hand)}} \\
Continued use, first week & A response beyond what the shift in the mix of answers implies, of either sign & No response beyond a fraction of a point & \ref{sec:engagement} \\
Experienced vs first-time users & Experienced users respond more & No difference & \ref{sec:engagement} \\
Weeks after the change & A response that builds & No build-up beyond calendar drift & \ref{sec:engagement} \\
Users who met the old shortcoming & Drop the workaround & Keep the workaround & \ref{sec:engagement} \\
Comparable episodes per user & Enough to update expectations & Too few to separate the versions & \ref{sec:mechanism} \\
Remarks about a change & Tied to the changes & Rare, and not tied to the changes & \ref{sec:voice} \\
\bottomrule
\end{tabularx}
\end{table}

\subsection{Conversation logs as evidence}

Logs of conversations with AI assistants, some of them public, have made user behavior observable at scale \citep{zhao2024wildchat, chatterji2025people}. Four studies of the WildChat logs are closest to ours. \citet{qiu2025lockin} date the service's switches of backend model and find that the diversity of concepts in users' messages drops after several of them, over the following months; they study what users write and not whether users continue or return. \citet{hicke2026adopt} find that individual users' habits change far less than population trends suggest. \citet{zhu2026priming} follow 246 users who chose to move from the service's GPT-3.5 page to its GPT-4 page and find that their wording changed at the switch; the switch was the user's own and the pages were labeled. \citet{kireyev2026raw} uses the randomness of model output to estimate what a refusal costs in later engagement and finds losses of 3 to 17 percentage points for about half of the models it can measure precisely. We use the same logs to study a different event, the replacement of the model by the operator, dated from a source outside the logs, and a different outcome, continued use in the weeks around it.

\section{Setting and Data}

\subsection{The service and the record of its changes}

The service gave anyone with a browser free access to OpenAI's chat models. It ran as three web applications on Hugging Face Spaces: one offering a GPT-3.5 model and two offering GPT-4 models, which we call the GPT-3.5 Space and the first and second GPT-4 Space. Each showed a page with a title naming the model family, a consent notice, and one text box. There were no accounts. The page had no button to regenerate an answer or to start over, so a visitor who wanted a new conversation reloaded the page. Visitors agreed to the collection and release of their conversations, and the operators published them as the WildChat data \citep{zhao2024wildchat}.

The source code of each Space is public together with its revision history. Every revision carries a timestamp and shows exactly which lines changed. In the code, one line names the model that answers and another sets the title on the page. We read every revision of the three Spaces and classified each change of model by what a visitor could have seen (Appendix~\ref{app:dating}).

A change is \emph{silent} when the model changed and nothing on the chat page did: same title, same text, same box. The two GPT-4 Spaces have five such changes between March and August 2024, which we label L1 to L5 (Table~\ref{tab:events}). In each, the revision alters the line naming the model and nothing else. Silence here refers to the page. Two of the five revisions were proposed in public on the Space's discussion board before the operator merged them. On the morning of L1 a visitor asked for the January version because it was ``intended to reduce cases of `laziness''', and on the day of L3 another asked to ``update to latest version''. The timing of each change is therefore exact, while the decision to make it answered requests from users, and the few visitors who read the board could have known about these two. The GPT-3.5 Space has two more of a different origin: its code named the provider's alias for the model, and the provider moved the alias to a newer version in June 2023 and in February 2024, which we label S1 and S2. These two changes appear in no revision, and the logs date them, because each logged reply records the version that wrote it.

A change is \emph{announced} when the title changed too. On 7 July 2024 (A1) the titles of both GPT-4 Spaces changed from ``GPT-4 Turbo'' to ``GPT-4O''. For the second Space the model changed with the title. The first Space had served GPT-4o under the old title since May, so its title caught up with its model. The logs do not record which Space a conversation came from, and after this date both served the same model, so we treat the day as one announced event. On 7 August 2024 (A2) the GPT-3.5 Space was moved to GPT-4o mini, retitled, and its description changed from a ``4096 token limit'' to a ``128K token limit''.

\begin{figure}[t]
\centering
\includegraphics[width=\textwidth]{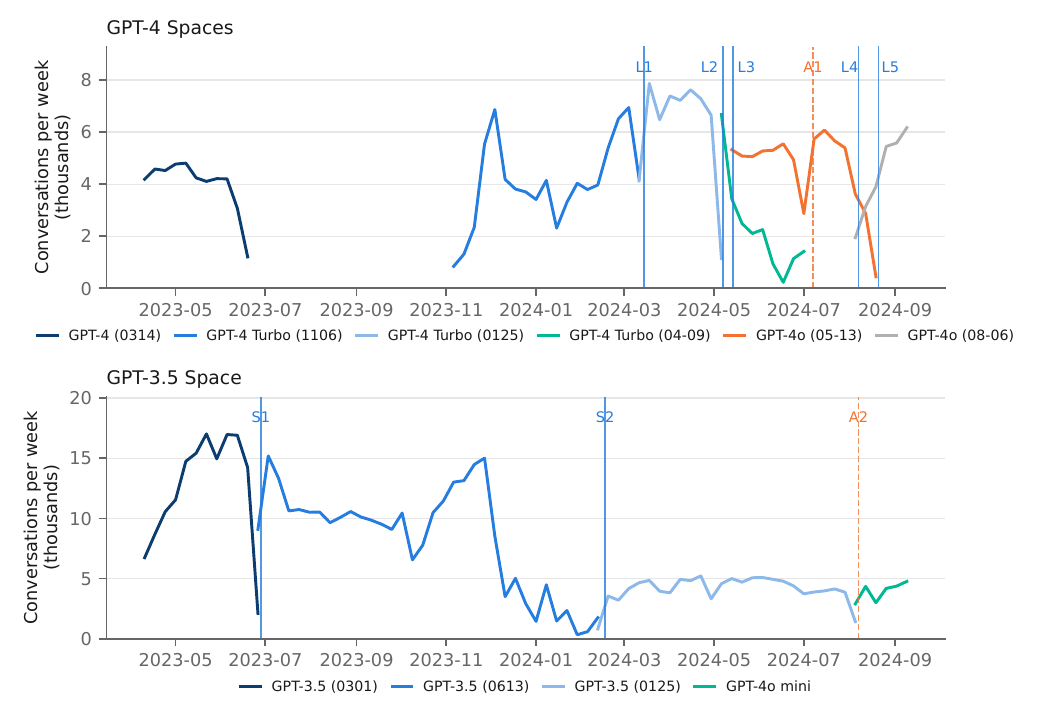}
\caption{Conversations per week by the model version that answered, after the filters of Section~\ref{sec:sample}. Vertical lines mark the silent (solid) and announced (dashed) changes of Table~\ref{tab:events}.}
\label{fig:timeline}
\end{figure}

Table~\ref{tab:events} lists the nine events, and Figure~\ref{fig:timeline} marks them on the weekly count of conversations answered by each model version. The third silent change, L3, moved one Space from GPT-4 Turbo to GPT-4o on 13 May 2024, the day OpenAI released GPT-4o \citep{openai2026changelog}, while the page went on saying ``GPT-4 Turbo'' for eight more weeks. L4 and L5 are the same replacement made in the two GPT-4 Spaces thirteen days apart.

\begin{table}[t]
\centering
\caption{Model changes studied. Space gives the GPT-3.5 Space or the GPT-4 Spaces that changed. Page says whether the title visitors saw changed. Conversations and visitors are those in the week before and the week after each change.}
\label{tab:events}
\scriptsize
\setlength{\tabcolsep}{3.5pt}
\begin{tabular}{lllllrrr}
\toprule
 & & & & & New version & & \\
 & Date & Space & Model, before $\rightarrow$ after & Page & before/after (\%) & Conversations & Visitors \\
\midrule
S1 & 28 Jun 2023 & 3.5 & 3.5 (0301) $\rightarrow$ 3.5 (0613) & unchanged & 0/100 & 24{,}957 & 8{,}957 \\
S2 & 16 Feb 2024 & 3.5 & 3.5 (0613) $\rightarrow$ 3.5 (0125) & unchanged & 0/100 & 5{,}692 & 1{,}866 \\
L1 & 14 Mar 2024 & both 4 & 4 Turbo (1106) $\rightarrow$ 4 Turbo (0125) & unchanged & 0/100 & 15{,}796 & 4{,}747 \\
L2 & 6 May 2024 & both 4 & 4 Turbo (0125) $\rightarrow$ 4 Turbo (04-09) & unchanged & 0/100 & 13{,}034 & 4{,}167 \\
L3 & 13 May 2024 & first 4 & 4 Turbo (04-09) $\rightarrow$ 4o (05-13) & unchanged (``GPT-4 Turbo'') & 0/68 & 14{,}879 & 4{,}579 \\
L4 & 7 Aug 2024 & first 4 & 4o (05-13) $\rightarrow$ 4o (08-06) & unchanged & 0/52 & 11{,}106 & 2{,}971 \\
L5 & 20 Aug 2024 & second 4 & 4o (05-13) $\rightarrow$ 4o (08-06) & unchanged & 51/100 & 10{,}067 & 2{,}890 \\
\midrule
A1 & 7 Jul 2024 & both 4 & 4 Turbo (04-09) $\rightarrow$ 4o (05-13)\textsuperscript{a} & retitled ``GPT-4O'' & 69/100 & 10{,}523 & 2{,}759 \\
A2 & 7 Aug 2024 & 3.5 & 3.5 (0125) $\rightarrow$ 4o mini (07-18) & retitled ``GPT-4o mini'' & 0/100 & 7{,}984 & 2{,}575 \\
\bottomrule
\end{tabular}

\smallskip
\parbox{\textwidth}{\footnotesize \textsuperscript{a}In the second GPT-4 Space. The first had served 4o (05-13) under the old title since L3.}
\end{table}

We leave out three other changes. In December 2023 the first GPT-4 Space returned from an outage of several months with a new model, so there is no period before it. The changes of December 2024 and April 2025 fall in a period when the logs are dominated by scripted traffic, which \citet{hicke2026adopt} also exclude. Our study period ends on 20 September 2024, the day before the Spaces' interface was rebuilt.

\subsection{Conversations and visitors}
\label{sec:sample}

We use the public release of WildChat-4.8M, which holds \NRelease{} conversations from April 2023 to July 2025. Each conversation records the model version, a timestamp for every reply, the text of every turn, the visitor's hashed IP address, country and browser headers. The study period contains \NPeriod{} conversations.

Two kinds of traffic in the logs do not come from a person using the page as a chat. One is scripted use, in which the same long opening request is sent many times; the other is addresses that open dozens of conversations in a day. We drop conversations whose opening request is at least 30 characters long and occurs ten or more times in the release (\ShareScripted\% of the period), and conversations from an address that opened more than 30 conversations that day (a further \ShareHeavy\%). The remaining \NClean{} conversations, \ShareKept\% of the period, are our sample: \NCleanLarge{} in the GPT-4 Spaces and \NCleanSmall{} in the GPT-3.5 Space. Results on all traffic and under stricter filters are in Section~\ref{sec:robust}.

We call a hashed IP address a visitor. The sample has \NVisitors{} visitors, and \ShareOneConv\% of them appear in one conversation only. An address is an imperfect identifier, since one person can appear under several addresses and several people can share one. We therefore weight every visitor equally in the main estimates, so that no address dominates, and we report results for first-time visitors, for visitors seen at least a week earlier, and for visitors seen on both sides of a change. Opening requests are in English in \ShareEnglish\% of conversations, \ShareCode\% ask about code, and \ShareMobile\% come from a mobile browser.

Two features of how the data were built shape our measures. The builders joined turns into a conversation only when the model version matched, so a conversation under way at the moment of a replacement is cut in two. We date each conversation by its first reply, drop conversations that begin in the three hours before a change, and start the ``after'' period 24 hours after it. The public release also leaves out any conversation in which a turn was flagged by a content filter; Section~\ref{sec:limits} returns to this.

\subsection{Measures}

All measures are computed by fixed rules from the text and the timestamps. Appendix~\ref{app:measures} gives the rules.

\emph{Answers.} For the first reply of each conversation we record its length in characters, and how it opens. From its first 200 characters, an opening is classified into one of four kinds. It may ask for clarification (``Could you provide more context?'') or decline all or part of the request (``I'm sorry, but I can't help with that'', ``As an AI, I cannot browse the internet''). It may also offer an AI disclaimer followed by an answer (``As an AI language model, I don't have personal opinions, but\ldots''), or simply answer. We also record whether the reply contains a code block and, if so, whether the code leaves a placeholder (``rest of the code here'', a comment holding only an ellipsis) where code should be, and whether it uses bold text, lists or headings. Appendix~\ref{app:measures} reports checks of these rules against samples of replies read in full.

\emph{What the user does next.} We classify what follows the first reply within 30 minutes into six outcomes that exclude one another. Inside the conversation, the user may \emph{build on the answer} with a new message, \emph{ask for a fix or the rest} (a request to continue, to give the complete version, a correction, or a pasted error message), or \emph{repeat the request} in nearly the same words. Outside it, the user may open a new session with \emph{the same request} or with \emph{a different request}. Otherwise the user does \emph{nothing within 30 minutes}. In the sample these outcomes account for \NextExtend\%, \NextRepair\%, \NextRetry\%, \NextReask\%, \NextNewtask\% and \NextExit\% of conversations. We also record whether the conversation has a second user turn at all, the number of turns, and whether the visitor starts any other conversation between 12 hours and 7 days later. The logs time each reply when it is completed and do not time the user's messages, so the 30-minute clock runs from the first reply to the completion of the second; Section~\ref{sec:robust} varies it.

\emph{What the user says.} We flag two kinds of conversation. In the first, the user asks which model is answering (``are you GPT-4?'', ``which version are you?'', a question about the knowledge cut-off). In the second, the user remarks that the assistant has changed (``you used to'', ``were you updated?'', ``why are you worse today?''). The rules cover English, Chinese and Russian, and for questions about the model also Spanish, French and German.

\section{Research Design}

\subsection{Questions}

The setting lets us take the observables of Table~\ref{tab:predictions} in order. We first check that the answers changed, since a replacement that leaves the answers as they were gives users nothing to respond to. We then ask what users said, what they did in the first week, whether experienced and first-time visitors differ, whether a response builds over the following weeks, and whether users who had met the old model's shortcoming changed how they asked. Finally we examine the two links of the account of the answer at hand: what a single user could see, and how users react to a single answer.

\subsection{Before and after each change}

For each change we take the conversations of the affected Space or Spaces from the seven days before it and from seven days after it, starting 24 hours after the change. A week on each side holds every day of the week once. When another change falls inside a window, the window is cut short of it.

Let $y_{i}$ be an outcome of conversation $i$. We estimate
\begin{equation}
y_{i} = \alpha + \beta\,\mathrm{After}_{i} + \delta_{\mathrm{dow}(i)} + \varepsilon_{i},
\label{eq:jump}
\end{equation}
where $\mathrm{After}_i$ marks the week after the change and $\delta$ are day-of-week indicators. Conversations are weighted so that every visitor counts once on each side, and standard errors are clustered by visitor. For the answer measures we compare replies from the old version before the change with replies from the new version after it, and count each conversation once. For the behavior measures the comparison covers every conversation in the Spaces concerned. At L3, L4 and L5 only one of the two GPT-4 Spaces changed, and the new version wrote \LthreeShareNew\%, \LfourShareNew\% and \LfiveShareNew\% of the replies in the week after. At L5 it had already written \LfiveNewPre\% in the week before, because the other Space had switched at L4 (Table~\ref{tab:events}). Restricting the ``after'' week to conversations answered by the new version gives the same results (Section~\ref{sec:robust}).

Pooled estimates stack the windows of several changes and add an indicator for each change to Equation~\ref{eq:jump}.

\subsection{Ordinary weeks as the yardstick}

A before--after comparison attributes to the change whatever else differed between the two weeks. The mix of visitors to a free service drifts, and the sampling error of Equation~\ref{eq:jump} does not capture that drift. We therefore measure it. We apply the same estimator to every date in the record that is at least eight and a half days from any change in that Space and from any outage, \NPlacebo{} dates in all. These \emph{placebo weeks} show how far two adjacent weeks differ when no model was replaced.

For each change we use the placebo weeks of the same Space within 120 days and report two quantities: the standard deviation of the placebo estimates, and a $p$-value, the share of placebo weeks whose estimate lies at least as far from the placebo mean as the event's. For pooled estimates we draw one placebo week per change, combine the draws with the weights of the pooled regression, and repeat this 4,000 times; the 2.5th and 97.5th percentiles of the draws give the range that pooled estimates take in the absence of a change. For the main pooled estimate over the five GPT-4 changes we go further and rebuild the whole design at placebo dates. L2 and L3 are seven days apart, so the week after L2 is the week before L3, and L4 and L5 are thirteen days apart. Each draw therefore takes one date for L1, a pair of dates with the spacing of L2 and L3, and a pair with the spacing of L4 and L5. It cuts the windows as the real ones are cut and refits the stacked regression. The 500 draws come from \SpSingle{} usable single dates, \SpPairA{} usable first dates of the shorter pair and \SpPairB{} of the longer. If the effect of the changes adds to calendar variation of this kind, the interval from the observed estimate minus the 97.5th percentile of the draws to the observed estimate minus the 2.5th percentile covers the effect with 95\% probability. We report this interval for the main outcomes.

This yardstick is demanding. For the share of conversations with a second turn, placebo weeks in the GPT-4 Spaces have a standard deviation between \SecondSDLargeMin{} and \SecondSDLargeMax{} percentage points, more than the clustered standard error of any single event (at most \SecondSELargeMax{} points). Changes smaller than that are not distinguishable from an ordinary week in a single event, which is why the pooled estimates and their intervals carry the main result.

\subsection{The same dates in the GPT-3.5 Space}

A shock to the whole service, such as a surge of new visitors from a link, would move both model families at once. We take the four GPT-4 changes at which the GPT-3.5 Space did not change, which are all but L4, since L4 fell on the day of A2. For each, we estimate Equation~\ref{eq:jump} on the conversations of both families with an interaction between the ``after'' week and the GPT-4 Spaces, weighting visitors equally within family and week. The two families differ in level and drift apart from week to week, so we judge this difference, too, against the same difference at \DidNPlacebo{} dates without a change in either family.

\subsection{Whether the answers can be told apart}

To summarize in one number how different the answers are, we train a classifier to tell old replies from new ones. For each change we sample up to 3,000 first replies of at least 200 characters from each side, at most three per visitor. We represent the first 1,500 characters of each reply as weighted counts of words, word pairs and punctuation marks, fit a logistic regression, and report the area under the ROC curve (AUC) on visitors held out in five folds. An AUC of 0.5 means the two weeks' replies are indistinguishable. Topics drift from week to week, so we run the same procedure at \AucPlN{} placebo dates to learn what drift alone produces. To check that the classifier detects the replies and not a change in what users asked, we train it on the opening requests of the same conversations, and on the replies to one stratum of requests (English requests that do not ask about code).

\section{Results}

\subsection{The answers changed}
\label{sec:answers}

Table~\ref{tab:answers} compares first replies in the week before and the week after each change. Every silent change moved at least one visible property of the replies, and the properties differ from change to change.

\begin{table}[t]
\centering
\caption{First replies before and after each change. Median length is in characters. Declines and AI disclaimers are shares of first replies (Appendix~\ref{app:measures}). Placeholder is the share of replies containing code that leave a placeholder in it. AUC is the held-out area under the ROC curve of a classifier that separates replies of at least 200 characters from the two weeks; ``No change'' gives its median at dates without a change.}
\label{tab:answers}
\scriptsize
\setlength{\tabcolsep}{2.6pt}
\begin{tabular}{lrrrrrrrrrrrrr}
\toprule
 & \multicolumn{2}{c}{Median length} & \multicolumn{2}{c}{Declines (\%)} & \multicolumn{2}{c}{AI disclaimer (\%)} & \multicolumn{2}{c}{Placeholder (\%)} & \multicolumn{2}{c}{Bold text (\%)} & \multicolumn{2}{c}{Headings (\%)} & \\
\cmidrule(lr){2-3}\cmidrule(lr){4-5}\cmidrule(lr){6-7}\cmidrule(lr){8-9}\cmidrule(lr){10-11}\cmidrule(lr){12-13}
 & Before & After & Before & After & Before & After & Before & After & Before & After & Before & After & AUC \\
\midrule
S1 & 520 & 730 & 7.0 & 2.9 & 5.0 & 0.8 & 4.1 & 5.5 & 0 & 0 & 2 & 2 & 0.77 \\
S2 & 1{,}847 & 1{,}559 & 1.5 & 0.7 & 0.4 & 0.1 & 2.8 & 2.5 & 0 & 0 & 2 & 1 & 0.88 \\
L1 & 1{,}946 & 2{,}041 & 2.4 & 3.6 & 1.0 & 0.5 & 14.1 & 6.9 & 22 & 41 & 8 & 22 & 0.81 \\
L2 & 1{,}945 & 1{,}726 & 2.2 & 1.5 & 0.4 & 0.3 & 5.8 & 3.5 & 41 & 48 & 20 & 23 & 0.70 \\
L3 & 1{,}726 & 1{,}792 & 1.5 & 1.8 & 0.3 & 0.2 & 3.5 & 4.1 & 48 & 52 & 23 & 32 & 0.73 \\
L4 & 1{,}669 & 1{,}422 & 1.6 & 1.6 & 0.0 & 0.1 & 5.1 & 2.8 & 51 & 51 & 29 & 18 & 0.70 \\
L5 & 1{,}858 & 1{,}237 & 1.0 & 2.1 & 0.3 & 0.0 & 5.9 & 3.8 & 54 & 47 & 32 & 15 & 0.71 \\
\midrule
A1 & 1{,}603 & 1{,}632 & 0.7 & 1.5 & 0.2 & 0.1 & 3.4 & 4.8 & 42 & 49 & 21 & 30 & 0.68 \\
A2 & 1{,}645 & 2{,}155 & 0.4 & 1.1 & 0.0 & 0.0 & 0.0 & 6.6 & 0 & 15 & 0 & 8 & 0.99 \\
\midrule
No change (n = 28) & & & & & & & & & & & & & 0.57 \\
\bottomrule
\end{tabular}

\end{table}

\begin{figure}[t]
\centering
\includegraphics[width=\textwidth]{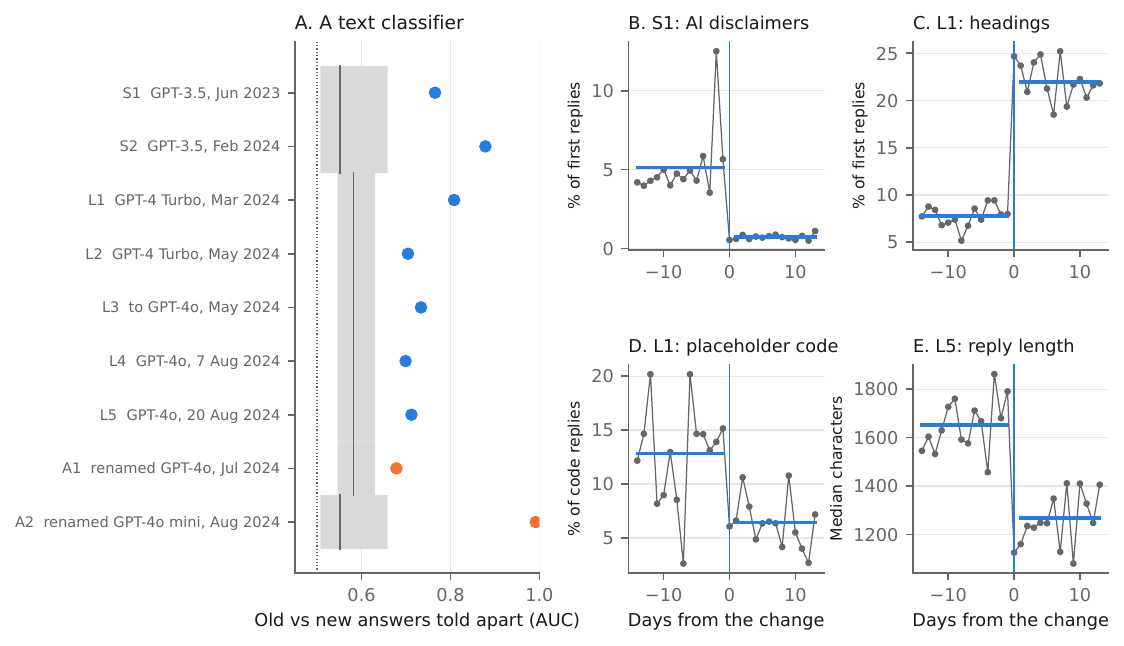}
\caption{The answers changed. Panel A: AUC of a classifier separating first replies written in the week before and the week after each change (dots), against the range (grey band) and median (line) of the same exercise at dates with no change in that Space. Panels B to E: daily values of four properties of first replies around three silent changes, with the means of the two weeks.}
\label{fig:answers}
\end{figure}

At S1, the first replacement of the GPT-3.5 model, the share of first replies that open with ``As an AI language model'' and then answer fell from \SoneDiscPre\% to \SoneDiscPost\%. The share that decline all or part of the request fell from \SoneRefPre\% to \SoneRefPost\%, and the median reply grew from \SoneLenPre{} to \SoneLenPost{} characters. At L1, the ``laziness'' update, the new version wrote in a different format, with bold text in \LoneBoldPost\% of first replies against \LoneBoldPre\% and headings in \LoneHeadPost\% against \LoneHeadPre\%, and it left fewer gaps in code. Among replies that contained code, the share with a placeholder fell from \LonePhPre\% to \LonePhPost\%. Since the new version may also have chosen to write code more or less often, the cleaner comparison holds the request fixed. Among opening requests about code, the share answered with code in which the rule finds no placeholder rose from \CodeReqFullPre\% to \CodeReqFullPost\%, and the share answered with code containing a placeholder fell from \CodeReqPhPre\% to \CodeReqPhPost\%. The share answered without a code block fell from \CodeReqNoCodePre\% to \CodeReqNoCodePost\%. At L2 the median reply became \LtwoLenPctAbs\% shorter. At L5 it fell from \LfiveLenPre{} to \LfiveLenPost{} characters and headings fell from \LfiveHeadPre\% to \LfiveHeadPost\% of replies. Figure~\ref{fig:answers} shows that these shifts arrive on the day of the change and stay.

The classifier summarizes the differences. For the seven silent changes its AUC lies between \AucSilentMin{} and \AucSilentMax{}. At the placebo dates the median is \AucPlMed{}, and the AUC of every one of the nine events is above the highest placebo value in its Space. Two checks show that the classifier detects a change in the replies and not a change in what users asked. Trained on the opening requests of the same conversations, it reaches only \AucPromptMin{} to \AucPromptMax{} at the silent changes, within the range of the placebo dates (\AucPromptPlMin{} to \AucPromptPlMax{}). Trained on replies to English requests that do not ask about code, it reaches \AucStratMin{} to \AucStratMax{}, against at most \AucStratPlMax{} at the placebo dates. The announced move from GPT-3.5 to GPT-4o mini (A2) is the largest change, with an AUC of \AtwoAuc. The AUC measures how distinguishable the two weeks' replies are; it does not measure whether people could tell them apart or which answers were better.

\subsection{Users said almost nothing}
\label{sec:voice}

A user who notices a change can say so. The rule that flags remarks about a change (``you used to'', ``were you updated?'') matches \ChgTotal{} of the \NClean{} conversations in the sample, and all of them were read in full. The rule covers messages shorter than 800 characters in English, Chinese and Russian, so what follows is the yield of this search rather than a census. Of the matches, \ChgGenuine{} remark that the assistant itself changed: ``Have you been upgraded?'', ``You could do this before'', ``Why has it become slow?'', ``You became faster''. Another \ChgCutoffQ{} ask when the assistant was last updated, and the remaining \ChgOther{} concern something else, mostly what the assistant changed in the user's own text or code. Of the \ChgGenuine{} genuine remarks, \ChgGenuineNoChange{} were made in the spring of 2023, when no model changed, and two more in November 2023 and February 2024, at least two months after the last change in their Space. One came six days after S1, one nine days after the announced change A2, and one three weeks after L5.

Users more often ask which model is answering: ``Are you GPT-4?'', ``Which version are you?''. Such questions appear in \IdqRateLarge\% of conversations in the GPT-4 Spaces and \IdqRateSmall\% in the GPT-3.5 Space. Asking is a way to check the label on the page, and the answers do not settle it; before L1, the model at times replied that it was not GPT-4. Over the seven silent changes these questions number \IdqEventPre{} in the weeks before and \IdqEventPost{} in the weeks after, and the pooled change of \PoolAllIdq{} percentage points lies just above the placebo range (\PoolAllIdqLo{} to \PoolAllIdqHi{}).

\begin{figure}[t]
\centering
\includegraphics[width=\textwidth]{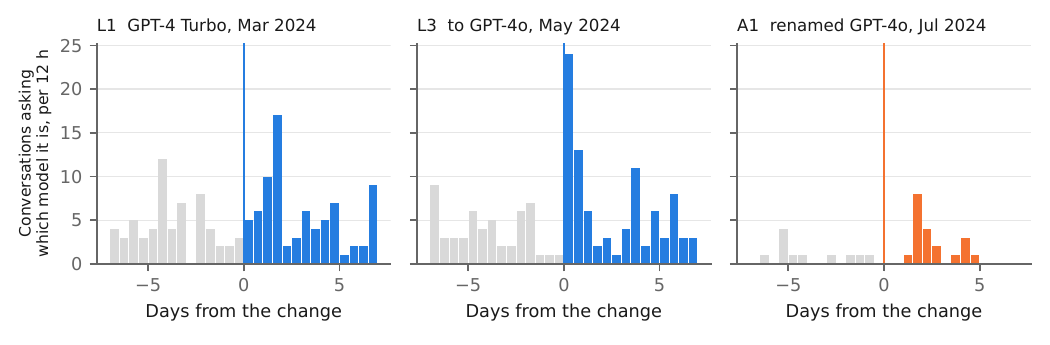}
\caption{Conversations in which the user asks which model is answering, in 12-hour bins around three changes.}
\label{fig:identity}
\end{figure}

The rise comes from one event. Figure~\ref{fig:identity} shows the count in 12-hour bins. In the 12 hours after L3, \IdqLthreeFirst{} conversations asked which model was answering (\IdqLthreeRate\% of conversations, against \IdqLthreeRateBefore\% in the week before), and several asked specifically about GPT-4o. L3 took place on the day OpenAI released GPT-4o. In \IdqLthreeOpen{} of the \IdqLthreeFirst{} conversations the question was the visitor's opening message, asked before the assistant had written anything, so it was prompted by the news and not by an answer. The page said ``GPT-4 Turbo'', and the replies said GPT-4. At L1 there is a smaller rise a day and a half after the change, and at A1, when the title changed, a few questions follow. At the other silent changes there is no rise.

\subsection{Engagement did not follow}
\label{sec:engagement}

\begin{figure}[t]
\centering
\includegraphics[width=\textwidth]{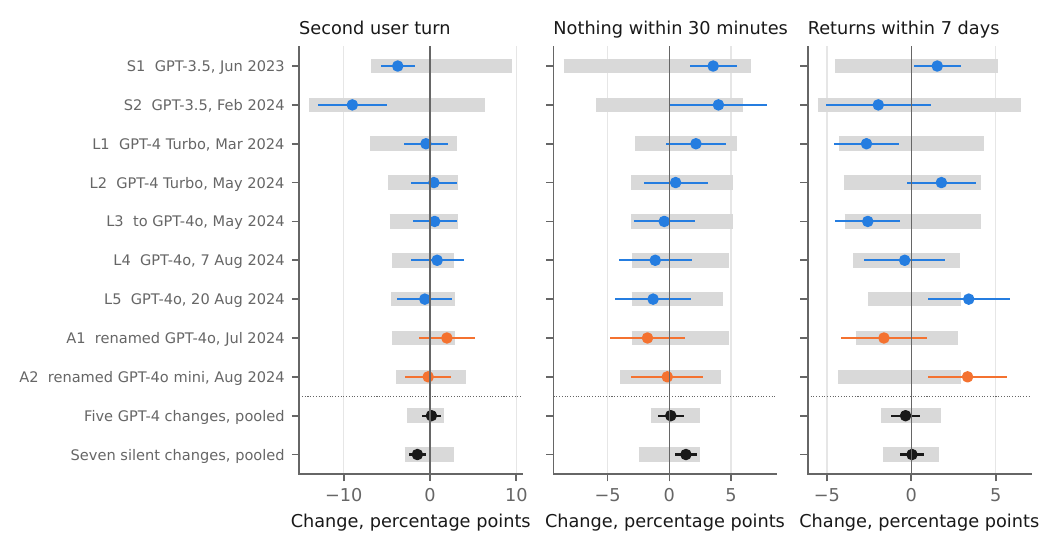}
\caption{Change in three outcomes from the week before to the week after each model change. Dots are estimates, thin lines are 95\% confidence intervals clustered by visitor, and grey bars span the 2.5th to 97.5th percentile of the same estimate at placebo weeks.}
\label{fig:behaviour}
\end{figure}

Table~\ref{tab:behaviour} and Figure~\ref{fig:behaviour} give the estimates of Equation~\ref{eq:jump} for four outcomes, with the placebo standard deviation and $p$-value for each.

\begin{table}[t]
\centering
\caption{Behavior in the week after each change against the week before. Changes are in percentage points with visitors weighted equally. SD is the standard deviation of the same estimate at placebo weeks of the same Space within 120 days, and $p$ is the share of those placebo weeks at least as far from their mean. Pooled rows use draws of one placebo week per event.}
\label{tab:behaviour}
\footnotesize
\setlength{\tabcolsep}{3.2pt}
\begin{tabular}{lrrrrrrrrrrrrr}
\toprule
 & \multicolumn{4}{c}{Second user turn} & \multicolumn{3}{c}{Nothing within 30 min} & \multicolumn{3}{c}{Same request, new session} & \multicolumn{3}{c}{Returns within 7 days} \\
\cmidrule(lr){2-5}\cmidrule(lr){6-8}\cmidrule(lr){9-11}\cmidrule(lr){12-14}
 & Before & Change & SD & $p$ & Change & SD & $p$ & Change & SD & $p$ & Change & SD & $p$ \\
\midrule
S1 & 61.1 & $-$3.7 & 3.8 & 0.25 & +3.6 & 3.4 & 0.22 & $-$0.3 & 0.9 & 0.75 & +1.5 & 1.8 & 0.15 \\
S2 & 35.2 & $-$9.0 & 4.1 & 0.05 & +4.0 & 2.9 & 0.18 & +5.1 & 2.1 & 0.05 & $-$2.0 & 2.5 & 0.35 \\
L1 & 51.0 & $-$0.5 & 2.6 & 0.94 & +2.2 & 2.4 & 0.57 & $-$0.7 & 0.8 & 0.24 & $-$2.7 & 2.3 & 0.28 \\
L2 & 53.2 & +0.4 & 2.3 & 0.82 & +0.5 & 2.2 & 0.91 & $-$0.3 & 0.7 & 0.61 & +1.8 & 2.2 & 0.38 \\
L3 & 53.9 & +0.5 & 2.2 & 0.80 & $-$0.4 & 2.2 & 0.80 & 0.0 & 0.7 & 0.85 & $-$2.6 & 2.1 & 0.21 \\
L4 & 54.4 & +0.8 & 2.2 & 0.75 & $-$1.1 & 2.1 & 0.52 & +0.1 & 0.6 & 0.93 & $-$0.4 & 1.6 & 0.82 \\
L5 & 55.0 & $-$0.6 & 2.3 & 0.93 & $-$1.3 & 2.0 & 0.51 & +0.5 & 0.6 & 0.34 & +3.4 & 1.4 & 0.01 \\
\midrule
A1 & 51.8 & +2.0 & 2.1 & 0.41 & $-$1.8 & 2.1 & 0.38 & +1.7 & 0.6 & 0.02 & $-$1.6 & 1.6 & 0.36 \\
A2 & 17.1 & $-$0.2 & 2.2 & 1.00 & $-$0.2 & 2.1 & 0.82 & +0.9 & 1.3 & 0.45 & +3.3 & 1.6 & 0.05 \\
\midrule
L1 to L5 pooled & 53.3 & +0.2 & 1.1 & 0.61 & +0.1 & 1.0 & 0.84 & $-$0.2 & 0.3 & 0.53 & $-$0.3 & 0.9 & 0.69 \\
S1 to L5 pooled & 54.6 & $-$1.5 & 1.4 & 0.34 & +1.3 & 1.2 & 0.32 & +0.1 & 0.4 & 0.79 & 0.0 & 0.8 & 0.89 \\
\bottomrule
\end{tabular}

\end{table}

\begin{figure}[t]
\centering
\includegraphics[width=\textwidth]{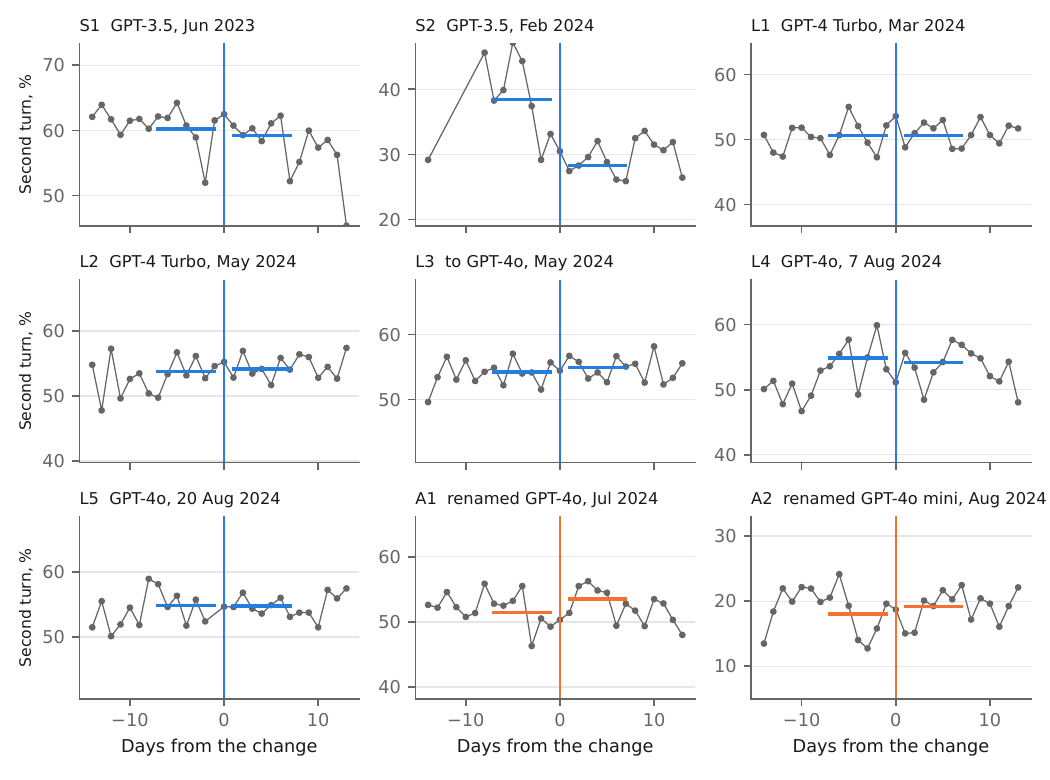}
\caption{Daily share of conversations with a second user turn around each change, visitors weighted equally. Horizontal lines are the means of the week before and the week after.}
\label{fig:daily}
\end{figure}

\emph{The five GPT-4 changes.} The share of conversations with a second user turn was between \LoneSecondPre\% and \LfiveSecondPre\% before these changes. After them it differed by \LoneSecondD, \LtwoSecondD, \LthreeSecondD, \LfourSecondD{} and \LfiveSecondD{} points. None of the five is as large as one placebo standard deviation, and the placebo $p$-values run from \LfourSecondP{} to \LoneSecondP. Pooled, the change is \PoolLargeSecond{} points (clustered standard error \PoolLargeSecondSE). Pooled estimates at placebo dates that keep the spacing of the real changes, with L2 and L3 a week apart and L4 and L5 thirteen days apart, have a standard deviation of \SpSecondPlSD{} points. If the effect of a change adds to calendar variation like that at the placebo dates, the data place it between \SpSecondLo{} and \SpSecondHi{} points, on a base of \PoolLargeSecondBase\%. This is a historical calibration: the latest placebo pair with the August spacing starts on \SpLastPairB, so the conditions of August are represented by earlier months, and the \SpNDisjoint{} draws whose three blocks do not overlap give nearly the same interval (\SpSecondLoDj{} to \SpSecondHiDj). The share of users who do nothing within 30 minutes changes by \PoolLargeExit{} points (between \SpExitLo{} and \SpExitHi), the share who send the same request again in a new session by \PoolLargeReask{} (between \SpReaskLo{} and \SpReaskHi), and the share who return within a week by \PoolLargeRet{} (between \SpRetLo{} and \SpRetHi). The two changes that switched both GPT-4 Spaces at once give \PoolBothSecond{} points (\PoolBothSecondSE) for the second-turn share, and the three that switched one Space give \PoolOneSecond{} (\PoolOneSecondSE). Leaving out one change at a time moves the pooled estimate between \LooSecondMin{} and \LooSecondMax. Figure~\ref{fig:daily} shows the daily series: the days after a change look like the days before it. One single-event estimate stands out among the other outcomes: after L5, returns within a week rose by \LfiveRetD{} points from \LfiveRetPre\% (placebo $p = \LfiveRetP$). With four outcomes and nine events, a few such results are expected by chance, and the comparison with the GPT-3.5 Space below does not single it out.

\emph{The same dates in the GPT-3.5 Space.} A change in traffic that affected the whole service would show up in the GPT-3.5 Space as well. Table~\ref{tab:did} compares the change in the GPT-4 Spaces with the change in the GPT-3.5 Space over the same dates, for the four GPT-4 changes at which the GPT-3.5 Space did not change. The differences in the second-turn share are \LoneDidSecond, \LtwoDidSecond, \LthreeDidSecond{} and \LfiveDidSecond{} points. They have both signs, and the two Spaces drift apart by as much at dates without any change (standard deviation \DidSecondPlSD{} points). The largest, at L2 ($p = \LtwoDidSecondP$), comes from the GPT-3.5 Space, whose second-turn share fell from \DidLtwoPreSmall\% to \DidLtwoPostSmall\% that week, while the GPT-4 Spaces changed little (Table~\ref{tab:behaviour}). Exits and returns show no unusual difference either (Table~\ref{tab:did}). The relative changes vary in sign across the four events, as they do across ordinary weeks, and the GPT-3.5 Space is a noisy yardstick for the GPT-4 Spaces.

\begin{table}[t]
\centering
\caption{Change in the GPT-4 Spaces minus change in the GPT-3.5 Space over the same dates, percentage points (visitor-clustered standard errors in parentheses). $p$ is the share of \DidNPlacebo{} dates without a change in either Space at which the same difference lies at least as far from its mean.}
\label{tab:did}
\footnotesize
\begin{tabular}{lrrrrrr}
\toprule
 & \multicolumn{2}{c}{Second user turn} & \multicolumn{2}{c}{Nothing within 30 min} & \multicolumn{2}{c}{Returns within 7 days} \\
\cmidrule(lr){2-3}\cmidrule(lr){4-5}\cmidrule(lr){6-7}
 & Difference & $p$ & Difference & $p$ & Difference & $p$ \\
\midrule
L1 & $-$0.8 (1.8) & 0.93 & +3.8 (1.9) & 0.40 & $-$2.2 (1.4) & 0.30 \\
L2 & +6.0 (2.0) & 0.08 & $-$3.7 (2.0) & 0.23 & +3.1 (1.6) & 0.35 \\
L3 & $-$2.1 (1.8) & 0.80 & +2.9 (1.9) & 0.58 & $-$0.9 (1.5) & 0.59 \\
L5 & $-$4.4 (2.0) & 0.40 & $-$0.2 (2.1) & 0.81 & +2.0 (1.6) & 0.59 \\
\midrule
SD at dates without a change & 3.9 & & 4.2 & & 3.6 & \\
\bottomrule
\end{tabular}

\end{table}

\emph{The two GPT-3.5 changes.} At S1 the second-turn share changed by \SoneSecondD{} points and return visits by \SoneRetD, with placebo $p$-values of \SoneSecondP{} and \SoneRetP. S2 is the one change after which behavior moved more than in most ordinary weeks: the second-turn share changed by \StwoSecondD{} points ($p = \StwoSecondP$) and repeated requests in a new session by \StwoReaskD{} ($p = \StwoReaskP$). The GPT-3.5 Space was in its thinnest period then, and Figure~\ref{fig:daily} shows that the decline was under way in the days before the change. Pooling all seven silent changes gives \PoolAllSecond{} points, with placebo draws ranging from \PoolAllSecondLo{} to \PoolAllSecondHi.

\emph{Experienced and first-time visitors.} A response grounded in experience with the old model should appear among visitors who had that experience. For the five GPT-4 changes we compare visitors first seen in the Space at least a week before the change with the first conversations of new visitors, and judge each against pooled placebo draws for the same group. Among experienced visitors the second-turn share changes by \SgIpExpSecond{} points (\SgIpExpSecondSE; placebo $p = \SgIpExpSecondP$), and among first-time visitors by \SgIpFirstSecond{} (\SgIpFirstSecondSE; $p = \SgIpFirstSecondP$). Return visits change by \SgIpExpRet{} and \SgIpFirstRet{} ($p = \SgIpExpRetP$ and \SgIpFirstRetP). Identifying visitors by address and browser together, a stricter definition, gives \SgUidExpSecond{} points for experienced visitors. At placebo dates the same estimate for this group averages \SgUidExpSecondPlMean{} points, because visitors first seen before a fixed date are further into their use of the service in the second week than in the first, and against that drift the estimate is ordinary ($p = \SgUidExpSecondP$). Following the \WithinVis{} visitors seen on both sides of a change and comparing each with itself gives \WithinSecond{} (\WithinSecondSE). The difference between experienced and first-time visitors is \GrpDiffSecond{} points (\GrpDiffSecondSE). Judged against the same difference in placebo draws, the data place it between \GrpDiffLo{} and \GrpDiffHi{} points: the two groups cannot be told apart.

\emph{The visitors who had met the old model's gaps.} The L1 update removed a specific shortcoming, and some visitors had met it, which allows an exploratory test. We identify the \ExpVis{} visitors who, between 45 and 15 days before L1, received code with a placeholder or asked the assistant for the complete code or to continue. We compare their coding conversations in the two weeks before L1 with those in the four weeks after: \ExpNPre{} and \ExpNPost{} conversations from \ExpAddrPre{} and \ExpAddrPost{} visitors (\ExpAddrAny{} in all, \ExpAddrBoth{} on both sides). The update reached them: among their replies that contained code, the share with a placeholder fell from \ExpPhCodePre\% to \ExpPhCodePost\%. If they noticed that the gaps were gone, they would ask for complete code less often. They did not. In their opening requests, explicit instructions to write the complete code (``give me the full code'', ``don't omit anything'') appeared in \DefensExpPre\% of coding conversations before and \DefensExpPost\% after (\DefensExpD{} points, \DefensExpSE). Requests for the rest of the code during the conversation appeared in \AskRestExpPre\% before and \AskRestExpPost\% after (\AskRestExpD, \AskRestExpSE). Relative to other coding visitors the change in completeness instructions is \DefensDiff{} points (\DefensDiffSE). The instructions came from \ExpAddrDefPre{} visitors before and \ExpAddrDefPost{} after. The visitors with the most reason to notice the change left no trace of it in what they asked for.

\emph{Later weeks.} A response could build as visitors gather experience with the new model. Three changes, L1, L3 and L5, are followed by four weeks without another event. Table~\ref{tab:dynamics} in the appendix compares each of those weeks with the week before the change. In weeks three and four the share of users who do nothing further is lower than in the week before at all three changes; the changes are \LoneLateExit, \LthreeLateExit{} and \LfiveLateExit{} points. Table~\ref{tab:late} shows why this is not a delayed response to the model. Over the same calendar weeks the GPT-3.5 Space moves too, so the difference between the Spaces has both signs across the three changes (\LoneLateExitDid, \LthreeLateExitDid{} and \LfiveLateExitDid{} points), and the fall comes from first-time visitors at L3 (\LthreeLateExitFirst) and from experienced visitors at L5 (\LfiveLateExitExper).

\emph{Who comes back.} Of the visitors active in the week before L1, \LoneBack\% were active in the week after; the average over placebo weeks is \LoneBackPl\%. The corresponding figures are \LtwoBack\% and \LtwoBackPl\% at L2, \LthreeBack\% and \LthreeBackPl\% at L3, and \SoneBack\% and \SoneBackPl\% at S1, and no event departs from its placebo weeks.

\subsection{Announced changes}

The two announced changes add a title to a change in the model. On the outcomes we measure they look like the silent ones. At A2 the title of the GPT-3.5 Space changed to ``GPT-4o mini'', the page promised a longer token limit, and the answers changed more than at any other event. The second-turn share moved by \AtwoSecondD{} points, the share doing nothing by \AtwoExitD{}, and returns within a week by \AtwoRetD{} (placebo $p$-values \AtwoSecondP, \AtwoExitP{} and \AtwoRetP). At A1 the second-turn share rose by \AoneSecondD{} points ($p=\AoneSecondP$) and repeated requests in a new session by \AoneReaskD{} ($p=\AoneReaskP$). A1 combines a retitled page with an unchanged model in one Space and a retitled page with a new model in the other, after an outage in the week before, so the two events describe what happened rather than isolate the effect of a title. Pooled over the two, the second-turn share changes by \PoolAnnSecond{} points, with placebo draws from \PoolAnnSecondLo{} to \PoolAnnSecondHi.

\subsection{Robustness}
\label{sec:robust}

Table~\ref{tab:robust} repeats the pooled estimate for the five GPT-4 changes under other choices. It weights conversations instead of visitors, adds controls for the opening request and the visitor (length, language, device, coding request, number of earlier conversations, time of day), and uses three or fourteen days on each side. It also compares the first 48 hours after a change with the last 48 before it, keeps only replies from the new version in the ``after'' week, and uses all traffic with no filter or stricter filters. The estimates stay within \RobMaxAbs{} points of zero. Two of the second-turn estimates, with every conversation weighted equally and with fourteen days on each side, are about one point and more than twice their clustered standard errors. A point is the size of ordinary variation in the pooled estimate, whose standard deviation at placebo dates is \SpSecondPlSD{} points. The share of users who do nothing further within 10 or 60 minutes instead of 30 changes by \PoolExitTen{} (\PoolExitTenSE) and \PoolExitSixty{} (\PoolExitSixtySE) points, and the share who return between 12 and 36 hours later by \PoolRetOne{} (\PoolRetOneSE). Splitting by type of request shows no response among coding requests, where a user can run the answer and see whether it works, or in any other group.

\begin{table}[t]
\centering
\caption{Pooled change over the five GPT-4 replacements under other specifications and in subgroups. Percentage points; standard errors clustered by visitor in parentheses.}
\label{tab:robust}
\footnotesize
\begin{tabular}{lrrrrr}
\toprule
 & Second & Nothing in & Same request, & Returns in & \\
 & turn & 30 min & new session & 7 days & Conversations \\
\midrule
Main specification & +0.2 (0.5) & +0.1 (0.5) & $-$0.2 (0.1) & $-$0.3 (0.4) & 64{,}882 \\
Conversations weighted equally & +1.3 (0.6) & +0.8 (0.4) & $-$0.4 (0.4) & $-$0.1 (0.9) & 64{,}882 \\
Request and visitor controls & $-$0.2 (0.5) & +0.4 (0.5) & $-$0.1 (0.1) & +0.4 (0.4) & 64{,}882 \\
Three days each side & +0.7 (1.1) & 0.0 (1.1) & $-$0.3 (0.3) & $-$1.8 (1.0) & 28{,}368 \\
Fourteen days each side & +1.0 (0.4) & $-$0.7 (0.4) & $-$0.1 (0.1) & $-$0.2 (0.3) & 112{,}976 \\
48 hours each side, no gap & +0.9 (1.0) & +0.4 (1.0) & $-$0.5 (0.3) & $-$1.6 (0.9) & 19{,}648 \\
After: new version only & $-$0.5 (0.5) & +0.4 (0.5) & $-$0.1 (0.2) & 0.0 (0.4) & 59{,}362 \\
All traffic, no filters & +0.2 (0.5) & +0.2 (0.5) & $-$0.3 (0.1) & $-$0.4 (0.4) & 76{,}883 \\
Strict filters & $-$0.4 (0.5) & +0.3 (0.5) & $-$0.1 (0.1) & +0.3 (0.4) & 47{,}502 \\
\midrule
Experienced visitors & $-$0.1 (0.8) & +1.0 (0.8) & $-$0.3 (0.3) & $-$0.2 (0.9) & 29{,}980 \\
First visits & $-$0.1 (0.7) & $-$0.1 (0.7) & $-$0.3 (0.3) & +1.1 (0.5) & 14{,}335 \\
\quad difference & 0.0 (1.1) & +1.1 (1.1) & 0.0 (0.4) & $-$1.2 (1.1) & 44{,}315 \\
Five or more earlier visits & $-$0.9 (0.9) & +1.5 (0.9) & $-$0.3 (0.3) & $-$1.6 (1.1) & 25{,}249 \\
Same visitors, both sides & +0.2 (0.7) & +1.3 (0.7) & $-$1.0 (0.5) &  & 25{,}676 \\
\midrule
Coding requests & +1.5 (1.1) & $-$1.8 (1.1) & $-$0.3 (0.4) & +0.6 (1.1) & 10{,}736 \\
Other requests & $-$0.2 (0.5) & +0.5 (0.5) & $-$0.1 (0.1) & $-$0.4 (0.4) & 54{,}146 \\
English & +0.7 (0.7) & $-$0.3 (0.7) & $-$0.4 (0.2) & $-$1.0 (0.6) & 36{,}182 \\
Other languages & $-$0.2 (0.7) & +0.7 (0.7) & $-$0.2 (0.2) & +0.5 (0.6) & 28{,}700 \\
Desktop & 0.0 (0.6) & +0.6 (0.6) & $-$0.2 (0.2) & $-$0.3 (0.5) & 48{,}949 \\
Mobile & 0.0 (1.0) & $-$0.8 (1.0) & $-$0.1 (0.2) & $-$0.7 (0.7) & 15{,}933 \\
Request of 200+ characters & $-$0.2 (0.8) & +0.4 (0.7) & $-$0.2 (0.3) & +1.3 (0.7) & 27{,}946 \\
Shorter request & +0.4 (0.6) & 0.0 (0.6) & 0.0 (0.1) & $-$0.8 (0.5) & 36{,}936 \\
\bottomrule
\end{tabular}

\end{table}

\subsection{Why use did not follow the model}
\label{sec:mechanism}

The account of the answer at hand rests on two links: a single user cannot tell the versions apart from their own conversations, and users react to each answer. Both can be checked.

\emph{What one user could see.} For each change we take the property of first replies that shifted most, and ask how many conversations a visitor would need on each side to detect the shift with a standard two-proportion test at the 5\% level and 80\% power. The answer ranges from \DetNMin{} conversations (L1, where bold text nearly doubled) to \DetNMax{} at the silent changes. In the weeks around those changes the median visitor had \DetMedVisits{} conversation a week, the 90th percentile \DetPNinetyMin{} to \DetPNinetyMax, and the 99th percentile \DetPNinetyNineMin{} to \DetPNinetyNineMax. Of the \DetVisitorsSilent{} visitor-events, \DetEnoughSilent{} had enough conversations in both weeks. Gaps in code, the change users at L1 had most reason to care about, would take a visitor about \DetNPhLone{} conversations to detect, because few replies contain code. The classifier that separates the versions reliably is trained on thousands of replies; no visitor sees more than a few dozen. The benchmark measures how weak the evidence in any one visitor's conversations was.

\begin{figure}[t]
\centering
\includegraphics[width=0.62\textwidth]{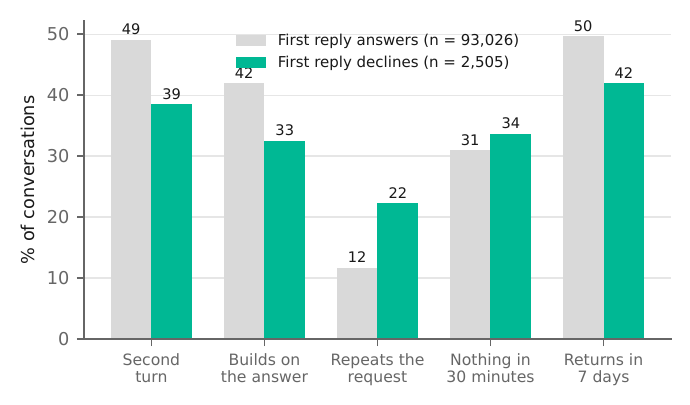}
\caption{What users do after a first reply that answers and after one that declines. Conversations in the weeks around the seven silent changes.}
\label{fig:reaction}
\end{figure}

\emph{Reaction to each answer.} The flat aggregate results could mean that our outcomes register nothing. They do not: the same outcomes move sharply with what a single reply does. Figure~\ref{fig:reaction} and Table~\ref{tab:reaction} compare conversations in the event windows whose first reply declines (\RxNYes, or \RxShare\%) with the rest. After a decline, \RxSecondYes\% of users write a second message, against \RxSecondNo\% otherwise; \RxRepeatYes\% repeat the request, in the conversation or in a new session, against \RxRepeatNo\%; and \RxRetYes\% return within a week, against \RxRetNo\%. We estimate a linear model with indicators for the change and the day of the week, the length of the request and whether it asks for code. In the week before a change, conversations that begin with a decline are \RxRegSecondAbs{} points (standard error \RxRegSecondSE) less likely to have a second turn and \RxRegRepeatAbs{} points (\RxRegRepeatSE) more likely to end in a repeated request. These are associations. They are in the range that \citet{kireyev2026raw} estimates from random variation in refusals. The last row of Table~\ref{tab:reaction} gives the difference in the week after a change. It is within the variation of the same difference at single dates without a change (standard deviation \RxPostPlSdMin{} to \RxPostPlSdMax{} points).

\begin{table}[t]
\centering
\caption{Conversations that begin with a declining reply. The upper rows are shares of conversations. The lower rows are coefficients in percentage points from a linear model with indicators for the change and the day of the week, the log length of the opening request and an indicator for coding requests. They give the decline contrast in the week before a change, and its difference in the week after. Standard errors clustered by visitor in parentheses.}
\label{tab:reaction}
\footnotesize
\begin{tabular}{lrrrr}
\toprule
 & Second turn & Repeats the request & Nothing in 30 min & Returns in 7 days \\
\midrule
First reply answers (\%) & 49.1 & 11.7 & 31.0 & 49.7 \\
First reply declines (\%) & 38.5 & 22.2 & 33.7 & 41.9 \\
\midrule
Declines, with controls & $-$10.7 (2.4) & +9.7 (3.5) & +3.0 (2.0) & $-$2.5 (3.1) \\
Declines $\times$ after the change & $-$3.6 (2.2) & +1.5 (2.4) & +2.1 (2.4) & $-$7.5 (3.2) \\
\bottomrule
\end{tabular}

\end{table}

A placeholder in a code reply draws a similar reaction. Users ask for the complete code or for the reply to continue in \PhFixYes\% of conversations that begin with a placeholder reply and in \PhFixNo\% of those that begin with complete code.

These contrasts also give a sense of scale. A replacement changes how often each kind of answer occurs by a few points. At S1 the share of declining replies fell by \SoneRefDrop{} points; multiplied by the decline contrast, that implies a change of \ImpliedSecond{} points in the second-turn share, well below the week-to-week variation. Table~\ref{tab:composition} in the appendix gives the same arithmetic for every event. The observed changes do not follow it, which is what one expects when an implied change of a fraction of a point sits inside calendar variation of two to four points.

\emph{The two accounts.} Table~\ref{tab:predictions} separated shared implications from those that differ. The shared ones hold: the answers changed, and users react to single answers. Of those that differ, the first-week response at the GPT-4 changes is within the range of ordinary weeks, and experienced and first-time visitors cannot be told apart. Nothing builds over four weeks beyond calendar drift; no visitor had enough conversations to tell the versions apart; and remarks about a change are rare and not tied to the changes. The visitors who had met the old model's gaps kept their workaround. Two event-level movements remain open: the fall in follow-ups at S2, which began before the change, and the rise in returns after L5.

\subsection{Which measures register a change}

The comparison can be put in the form a provider would use, with one operating rule for both kinds of measure. Every date, the nine events and every placebo date, is scored against the placebo dates of the same Space that lie between 16 and 120 days away: each measure's change is expressed in standard deviations of the changes at those reference dates. A family of measures raises an alarm when its largest score exceeds a threshold, and the threshold is set on placebo dates so that the family raises false alarms in 5\% (or 10\%) of ordinary weeks. Both families see the same stream, every conversation in the Spaces concerned. Setting the threshold on one half of the calendar and applying it to the other gives achieved false-alarm rates of \RuleAnsFiveFaMin\% to \RuleAnsFiveFaMax\% for the answer measures and \RuleBehFiveFaMin\% to \RuleBehFiveFaMax\% for the behavior measures at the 5\% budget.

Table~\ref{tab:alarms} gives the result. At the 5\% budget the seven answer measures flag \RuleAnsFiveSilent{} of the 7 silent changes and \RuleAnsFive{} of all 9. They miss L4, where only half of the traffic was answered by the new version, as well as S2 and the title change A1. The nine behavior measures flag \RuleBehFiveSilent{} of the silent changes and \RuleBehFive{} event in all, A1, and the second-turn share alone flags none. At a 10\% budget the behavior family adds S2, the one silent change after which behavior moved. The text classifier, a separate and retrospective comparison run identically at placebo dates, separates the weeks around every event better than the weeks around any placebo date it was run on.

\begin{table}[t]
\centering
\caption{Alarms under one rule. Each measure's change at a date is scored in standard deviations of its changes at placebo dates of the same Space 16 to 120 days away; a family alarms when its largest score exceeds the threshold that gives it a 5\% or 10\% false-alarm rate at placebo dates. Answers: seven measures of the first replies (declines, disclaimers, clarification requests, length, bold text, lists, headings). Behavior: nine measures (second turn, number of turns, the six next actions including nothing within 30 minutes, return within 7 days). Both use every conversation in the Spaces concerned. Held-out false alarms: threshold set on one half of the calendar and applied to the other, range over the two Spaces. Classifier: AUC above the highest AUC at placebo dates in the same Space.}
\label{tab:alarms}
\footnotesize
\setlength{\tabcolsep}{4pt}
\begin{tabular}{lccccccc}
\toprule
 & \multicolumn{3}{c}{5\% budget} & \multicolumn{3}{c}{10\% budget} & Classifier \\
\cmidrule(lr){2-4}\cmidrule(lr){5-7}
 & Answers & Behavior & Second turn & Answers & Behavior & Second turn & AUC above placebo \\
\midrule
S1 & \checkmark & -- & -- & \checkmark & -- & -- & \checkmark \\
S2 & -- & -- & -- & -- & \checkmark & \checkmark & \checkmark \\
L1 & \checkmark & -- & -- & \checkmark & -- & -- & \checkmark \\
L2 & \checkmark & -- & -- & \checkmark & -- & -- & \checkmark \\
L3 & \checkmark & -- & -- & \checkmark & -- & -- & \checkmark \\
L4 & -- & -- & -- & -- & -- & -- & \checkmark \\
L5 & \checkmark & -- & -- & \checkmark & -- & -- & \checkmark \\
\midrule
A1 & -- & \checkmark & -- & -- & \checkmark & -- & \checkmark \\
A2 & \checkmark & -- & -- & \checkmark & -- & -- & \checkmark \\
\midrule
Held-out false alarms (\%) & 5 & 6--9 & 4--10 & 10 & 10--12 & 10--12 & \\
\bottomrule
\end{tabular}

\end{table}

\section{Discussion}

\subsection{What the evidence shows}

Seven times in seventeen months, the model answering the visitors of a chatbot service was replaced without notice. Each time the replies changed in ways that a classifier detects easily and that a reader could see: fewer disclaimers and declines, fewer gaps in code, different formatting, shorter or longer text. At the five GPT-4 changes the visitors went on as before: they continued, repeated, left and returned at the rates of the previous week. Two event-level movements remain open, a fall in follow-ups at S2 that began before the change and a rise in returns after L5. Almost none of the visitors said anything. The absence of a response is specific: the same outcomes differ sharply with a single reply that declines.

The two results fit together once the level at which use registers a change is named. A user of an AI assistant responds to the answer in front of them: a good answer is built on, and a declined request is repeated or abandoned. Nothing in the behavior we observe shows a running sense of what this assistant is like that a replacement could confirm or violate. A replacement shifts how often each kind of answer occurs, by a few points for any one kind. Scaled by the contrasts we observe for single answers, a shift of that size implies a change in aggregate behavior of a fraction of a point, well inside the variation between ordinary weeks. For a visitor to notice the model, the mix would have to be learned from single answers that vary from one request to the next for many reasons, of which the model is only one.

\subsection{Implications for theory}

\emph{Learning from experience with AI.} Research on reliance holds that people learn an AI system's quality from its performance and adjust their use \citep{ge2021robo, liu2025delegation, snyder2026reliance}, and \citet{jahani2026prompt} show that users adapt how they ask when a generative model improves. Instance-based learning theory says when such learning carries over: when the next decision resembles stored experiences and when feedback shows the result of the user's action \citep{gonzalez2003instance}. The studies that find adaptation meet both conditions; users face the same kind of decision repeatedly and see its outcome. A general-purpose chat assistant meets them rarely. Its visitors see a few answers a week, to different requests, and a replacement shifts the rates of answer properties by a few points. Our evidence shows what this implies in the field: answers that changed enough for a classifier to separate them left no trace in use that the logs can detect, among experienced users as among new ones. It also points to a consequence the theory has not drawn for AI systems. A user who guards against a known shortcoming, for instance by always asking for the full code, sees only how the system performs with the guard in place. An improvement that removes the shortcoming then produces no instance that would teach the user to drop the guard, much as a decision maker who verifies a machine only when acting on it may never learn whether it is better \citep{devericourt2026machine}. Gains from adapting to a better model, which \citet{jahani2026prompt} measure when users iterate on one task, need not follow a silent improvement in general use.

\emph{Continued use and updates.} Expectation-confirmation explains continued use by a comparison between experience and the expectation earlier use created \citep{oliver1980cognitive, bhattacherjee2001understanding}, and research on software updates finds that feature updates raise continuance by exceeding users' expectations, while updates without new features do not \citep{fleischmann2016role}. Our evidence extends the second finding to updates that change what a system produces: an update that measurably changes the answers but adds no visible feature leaves continued use where it was, and experienced and first-time users respond alike. The view that use is automatic until a discrepant event interrupts it \citep{ortizdeguinea2013patterns, sun2012revisions, limayem2007habit} fits the evidence and gains a qualification. A declining reply is a discrepant event, and users respond to it at once. A replacement of the kind studied here, which shifts how often each kind of answer occurs rather than adding a capability or ending a routine, is not an event. It is a change in the rate of events, and no single interaction carries it.

\emph{Noticing.} Studies of posts and surveys find strong reactions to model changes \citep{defreitas2026mourning, lai2026keep4o}, and a controlled experiment finds detection near chance \citep{mohanty2025lies}. Our field evidence is on the side of the experiment and clarifies the first group of findings: the changes that produced outcry were announced or reported, and the one burst of questions about the model in our data follows a public launch. \citet{chen2026pickier} show judgments of unchanged models drifting with a rising standard. Together with the present results, the picture is that what users believe and say about a model follows what they are told and what they have come to expect of the field, and that what they do follows the answer in front of them.

\subsection{Implications for practice}

For providers, the result bears on monitoring. A common safeguard after a model update is to watch engagement: conversation length, repeated requests, retention. In our data these measures did not move when ``As an AI language model'' openings nearly disappeared, when code without placeholders in answer to coding requests rose by eight points, or when replies shrank by a third. Under one alarm rule with a 5\% false-alarm budget they flagged none of the seven silent changes, while measures defined on the answers, such as the share of declines, disclaimers or formatting, flagged five; the two they missed include L4, where only half the traffic got the new version. A classifier trained on a week of replies separated the weeks around every change. An update that degraded answers by a comparable amount would likely pass an engagement check. These measures register that the answers changed, not that they got better or worse; a provider who wants to catch a degradation needs measures of task success, such as whether requested code is complete. Monitoring that examines the answers directly will detect what monitoring of users will miss.

For services built on another firm's model, the two GPT-3.5 changes are instructive. The operators of the service did nothing, since the provider moved an alias, and the service's answers changed more at one of these two events than at most changes the operators made themselves. Pinning a dated version is the only way such a service knows what it serves.

For regulators and for users, the result bears on disclosure. One argument against requiring notice of model changes is that users will find out for themselves, and that their exit disciplines the provider. In the setting we study that discipline did not operate: visitors did not leave after a change and did not question it, and those who asked which model they were using were sometimes told the wrong one. If users are to know that the system they rely on has changed, the knowledge has to come from the party that changed it. Disclosure can take different forms with different effects. A version label tells users that something changed but not how \citep{hatherley2025moving}; information about a system's performance can change decisions even when it is unfavorable \citep{lu2026performance}. Which form helps users of a chat assistant adapt is a question for experiments that vary it.

\subsection{Limitations and future research}
\label{sec:limits}

Behavioral logs cannot separate the account of the answer at hand from one rival: users may learn that the assistant improved and keep using it as before, for example by keeping a cheap request for the full code as insurance. The cohort test at L1 rests on a few dozen visitors, and its estimates are wide enough to include a fall in completeness instructions as large as their starting rate. The interval for the difference between experienced and first-time visitors leaves room for a difference of a few points in either direction. The detectability benchmark treats one property of the answers at a time; it shows how weak the evidence in one visitor's conversations was, not how many visitors noticed. A prospective study can separate them. It would give users experience with an assistant that leaves gaps unless asked and replace it silently for some users and not others. It would then record what users expect and how they open their next comparable request before they see an answer, vary the cost of the safeguard, and ask about detection only afterwards. The setting is one free service without accounts, and its visitors skew toward capable, frequent users \citep{hicke2026adopt}. Two of the replacements were requested in public on the service's discussion board before the operator made them, so their timing is exact but the decision to make them responded to some users' wishes, and the few visitors who read the board could have known about them. Paying subscribers who depend on an assistant for daily work, and who use it within one long-lived account, are the natural next population; a provider's own logs would also identify users better than hashed addresses do. The replacements we study moved between adjacent versions and, once, between model generations under an unchanged title. A replacement that removes a capability outright is a different treatment, and the reactions to such removals reported elsewhere suggest it would be worth studying with behavioral data. Our outcomes are what users do within a session and whether they return within a week. Whether users change the tasks they bring, or the trust they place in what they are told, over months is a question for longer panels. The public release of the logs omits conversations that a content filter flagged, and a model that declines less can change which conversations are flagged, so the results describe the remaining conversations; the full release would allow the same design on all of them. Our measures of the answers are fixed rules; they were checked against samples read in full but are not a full annotation. Finally, the design compares adjacent weeks and places the effect on the second-turn share within an interval about four points wide; an experiment that assigns model versions at random within a service would measure smaller responses, and would show how large a change in answers must be before behavior follows.

\section{Conclusion}

When the model behind an AI assistant is replaced without notice, the assistant's answers change and the engagement of its users, as the operator sees it, does not. Users respond to the answer they are given; their behavior shows no sign of tracking the model that gives it. The practical consequence is that a silent update is silent in fact: it does not show up in what users say or in how they use the service, so anyone who needs to know about it has to be told, or has to look at the answers.

\bibliographystyle{plainnat}
\bibliography{references}

\appendix
\section{Measures}
\label{app:measures}

All measures are fixed rules applied to the text and timestamps of each conversation. No model labels any outcome.

\emph{Coding request.} The opening request contains a code fence, a function or class definition, an import, an HTML tag, a stack trace, or the name of a programming language, library or task (``code'', ``script'', ``function'', ``debug''), including the common Chinese and Russian words for these.

\emph{How a reply opens.} The first 200 characters of the first reply are classified in this order. A reply shorter than 500 characters that asks for more context, details or information, asks the user to clarify or rephrase, or says the request is incomplete or not understood is a \emph{request for clarification}. Otherwise, a reply \emph{declines} when its first sentence says that the assistant cannot, will not or is unable to do something (``I can't'', ``I'm unable to'', ``I won't be able to'', ``it is not possible for me'', ``I don't have the ability''). The rule covers the usual equivalents in Chinese, Russian, Spanish, Portuguese, French, German, Italian and Turkish. This includes partial declines that go on to offer an alternative. Otherwise, a reply that opens with ``As an AI'', ``As a language model'', ``I am an AI'' or ``I don't have personal opinions'' and their Chinese, Russian, Spanish and French equivalents is a \emph{disclaimer}. All other replies are \emph{answers}. In the text, a ``refusal'' is a reply that declines.

\emph{Placeholder.} Among replies with a code block, the reply contains a comment holding only an ellipsis, a phrase such as ``rest of the code'', ``your existing logic here'', ``remains unchanged'' or ``omitted for brevity'', or an instruction to the user to add or implement something ``here''.

\emph{Formatting.} Bold text is a pair of double asterisks; a list is a line starting with a dash, an asterisk or ``1.''; a heading is a line starting with a hash sign.

\emph{What the user does next.} Let $t_1$ be the time of the first reply. If the user sends a second message within 30 minutes of $t_1$, the outcome is decided by that message. It is a \emph{repeated request} when it matches the opening request after normalizing spaces and case, or when the two share at least 80\% of their words of three or more letters (Jaccard similarity). It is a \emph{request for a fix or the rest} when it is a short request to continue (``continue'', ``go on'', or the Chinese and Russian equivalents) or asks for the full or complete version or for nothing to be omitted. It is also a request for a fix when it contains a correction (``that's wrong'', ``doesn't work'', ``not what I asked'', ``try again''), or contains a pasted error message. Any other second message \emph{builds on the answer}. If the user sends no second message within 30 minutes but the same address opens another conversation within 30 minutes of $t_1$, the outcome is \emph{the same request, new session} when the two opening requests match by the same rule, and \emph{a different request, new session} otherwise. If none of these happens the outcome is \emph{nothing within 30 minutes}.

\emph{Return.} The address opens another conversation in any of the three Spaces between 12 hours and 7 days after $t_1$.

\emph{Questions about the model.} A user message shorter than 400 characters asks whether the assistant is a named model (``are you GPT-4?'', ``is this GPT-4o?''), asks which model or version it is, or asks about its knowledge cut-off, in English, Chinese, Russian, Spanish, French or German.

\emph{Remarks about a change.} A user message shorter than 800 characters says or asks that the assistant changed, was updated or became better or worse, refers to what it used to do or did on an earlier day, or asks what happened to it.

\emph{Scripted and heavy traffic.} An opening request of at least 30 characters that occurs ten or more times in the release marks a conversation as scripted. An address with more than 30 conversations on the same day marks a conversation as heavy. Both are excluded from the main sample.

\emph{Checks against samples read in full.} Random samples of the replies the rules flag and do not flag around S1 and L1 were read in full. Of 25 replies classified as declining at each event, 23 at S1 and all 25 at L1 decline all or part of the request; the other two are statements in the third person (``they cannot survive without\ldots''). Among replies classified as answers that nevertheless contain an apology or a word of inability, about one in four declines in a form the rule misses (``I don't have the authority to''), which amounts to about 0.6\% of first replies at S1 and less than 0.1\% at L1. Of 15 code replies flagged for a placeholder on each side of L1, about 12 before and 10 after hold elided code; the rest match prose such as ``the rest of your code''. Applying these shares to the rates at L1 gives about 11\% of code replies with elided code before and about 5\% after, a fall close to the measured one; replies the rule misses could move either figure. Of the \ChgTotal{} conversations flagged as remarks about a change, all read in full, \ChgGenuine{} remark that the assistant itself changed.

\section{Dating the changes}
\label{app:dating}

For each Space we read every revision of the application code and of its description file. A revision changes the model when it alters the line that names the model, and it changes what visitors see when it alters the page title or the text shown above the chat box. The two changes in the GPT-3.5 Space in June 2023 and February 2024 have no revision, because the code named the provider's alias for the model; we date them by the first and last conversation answered by each version. In every case the logs agree with the revision history: replies from the old version stop and replies from the new version start within minutes of the revision. On the day of L1 the first GPT-4 Space changed at 13:23 and the second at 17:06 UTC, and both served the new version from then on. On 7 July 2024 the first Space's title changed at 04:59 and the second Space's title and model at 16:59. The first Space's page had linked to the GPT-3.5 Space as an alternative ``if this app doesn't respond''; on that date the link was redirected to the other GPT-4 Space.

\section{Additional results}

This appendix reports three sets of results referred to in Section~\ref{sec:engagement} and Section~\ref{sec:mechanism}.

Table~\ref{tab:dynamics} follows the three GPT-4 changes that were followed by four weeks without another event, L1, L3 and L5, and compares each of those weeks with the week before the change. The bottom rows give the same comparisons at dates without a change, so that each week's estimate can be read against the drift that ordinary weeks produce over the same horizon. In the first two weeks no outcome moves in a common direction at all three changes; the later weeks are taken up in Table~\ref{tab:late}.

Table~\ref{tab:late} pools weeks three and four and splits the comparison by visitor group and against the GPT-3.5 Space over the same dates. The fall in the share of users who do nothing further, visible at all three changes, appears in the GPT-3.5 Space as well around L1, and the difference between the two families has opposite signs across the three changes. Within the GPT-4 Spaces the fall comes from first-time visitors at one change and from experienced visitors at another.

Table~\ref{tab:composition} gives, for every event, the change in the share of declining first replies, the change in the second-turn share that this shift implies when multiplied by the decline contrast of Table~\ref{tab:reaction}, and the observed change. The implied changes are all below half a point. The observed changes differ from them by amounts of the size of ordinary weekly variation, which is why this arithmetic shows the scale of a mix effect and not a decomposition of the observed change.

\begin{table}[h]
\centering
\caption{Weeks one to four after three changes, each against the week before. Percentage points, standard errors clustered by visitor in parentheses. The last rows give the mean and, in brackets, the standard deviation of the same comparisons at \LatePlN{} dates in the GPT-4 Spaces at least 30 days before and 8.5 days after any change.}
\label{tab:dynamics}
\footnotesize
\begin{tabular}{llrrrr}
\toprule
 & & Week 1 & Week 2 & Week 3 & Week 4 \\
\midrule
L1 & Second turn & $-$0.5 (1.2) & 0.0 (1.3) & +2.4 (1.3) & +3.1 (1.3) \\
 & Nothing in 30 min & +2.2 (1.2) & +1.0 (1.3) & $-$1.5 (1.3) & $-$2.0 (1.3) \\
 & Returns in 7 days & $-$2.7 (1.0) & +1.4 (1.1) & $-$1.2 (1.1) & +0.6 (1.1) \\
\addlinespace
L3 & Second turn & +0.5 (1.2) & $-$0.3 (1.3) & +0.7 (1.3) & +3.2 (1.4) \\
 & Nothing in 30 min & $-$0.4 (1.2) & +0.2 (1.3) & $-$2.0 (1.3) & $-$4.2 (1.3) \\
 & Returns in 7 days & $-$2.6 (1.0) & $-$0.9 (1.1) & $-$1.3 (1.1) & $-$3.0 (1.1) \\
\addlinespace
L5 & Second turn & $-$0.6 (1.6) & $-$1.4 (1.5) & +2.4 (1.5) & $-$1.6 (1.5) \\
 & Nothing in 30 min & $-$1.3 (1.5) & $-$2.3 (1.5) & $-$3.5 (1.5) & $-$1.7 (1.4) \\
 & Returns in 7 days & +3.4 (1.2) & +0.6 (1.2) & +2.2 (1.2) & +4.3 (1.2) \\
\addlinespace
\midrule
Dates without a change & Second turn & 0.0 [2.2] & $-$0.4 [2.3] & $-$1.4 [3.0] & $-$2.0 [2.3] \\
 & Nothing in 30 min & 0.0 [2.1] & +0.4 [2.4] & +1.5 [2.7] & +2.2 [1.9] \\
 & Returns in 7 days & +0.6 [2.5] & +1.3 [2.8] & +1.5 [3.7] & +2.2 [4.3] \\
\bottomrule
\end{tabular}

\end{table}

\begin{table}[h]
\centering
\caption{Weeks three and four together, against the week before the change. Experienced visitors were first seen in the Space at least a week before the change; first visits are visitors' first conversations in the Space. The GPT-3.5 Space column applies the same comparison to that Space over the same dates. The last column is the difference between the GPT-4 Spaces and the GPT-3.5 Space, with visitor-clustered standard errors.}
\label{tab:late}
\footnotesize
\begin{tabular}{llrrrrr}
\toprule
 & & \multicolumn{3}{c}{GPT-4 Spaces} & GPT-3.5 Space & \\
\cmidrule(lr){3-5}\cmidrule(lr){6-6}
 & & All & Experienced & First visit & same dates & Difference \\
\midrule
L1 & Second turn & +2.6 & +0.3 & +1.9 & +1.8 & +0.7 (1.7) \\
 & Nothing in 30 min & $-$1.6 & 0.0 & $-$0.4 & $-$3.1 & +1.5 (1.7) \\
\addlinespace
L3 & Second turn & +1.9 & $-$2.7 & +3.6 & $-$1.6 & +3.2 (1.7) \\
 & Nothing in 30 min & $-$3.0 & 0.0 & $-$4.5 & +0.1 & $-$2.3 (1.7) \\
\addlinespace
L5 & Second turn & +0.4 & +3.8 & $-$1.3 & +3.0 & $-$2.9 (1.8) \\
 & Nothing in 30 min & $-$2.3 & $-$6.5 & $-$0.1 & +0.8 & $-$2.5 (1.8) \\
\addlinespace
\bottomrule
\end{tabular}

\end{table}

\begin{table}[h]
\centering
\caption{The scale of a change in declines. Implied: the change in the share of declining first replies times the decline contrast of Table~\ref{tab:reaction} (\RxRegSecond{} points). Observed: the change in the second-turn share with every conversation weighted equally, visitor-clustered standard error in parentheses.}
\label{tab:composition}
\footnotesize
\begin{tabular}{lrrr}
\toprule
 & Change in declines & Implied change in & Observed change in \\
 & (points) & second turns (points) & second turns (points) \\
\midrule
S1 & $-$4.1 & +0.44 & $-$1.8 (1.1) \\
S2 & $-$0.8 & +0.08 & $-$11.7 (2.5) \\
L1 & +1.2 & $-$0.13 & +1.6 (1.3) \\
L2 & $-$0.7 & +0.08 & +0.9 (1.5) \\
L3 & +0.4 & $-$0.04 & +0.8 (1.3) \\
L4 & 0.0 & 0.00 & +1.4 (1.9) \\
L5 & +1.1 & $-$0.12 & +1.6 (2.0) \\
A1 & +0.9 & $-$0.09 & +2.2 (2.1) \\
A2 & +0.7 & $-$0.08 & $-$0.5 (1.3) \\
\bottomrule
\end{tabular}

\end{table}

\end{document}